\documentclass[journal]{IEEEtran}
\usepackage{blindtext}
\usepackage{balance}		
\usepackage{cite}
\usepackage[pdftex]{graphicx}
\usepackage[cmex10]{amsmath}
\usepackage{amssymb}
\usepackage{siunitx}
\usepackage[tight,footnotesize]{subfigure} 
\usepackage{url}
\usepackage{mathrsfs}
\usepackage{amsthm}
\usepackage{multirow}
\usepackage{amsmath}
\usepackage{cleveref}
\usepackage{tabularx}
\usepackage{makecell}
\usepackage{booktabs}

\usepackage{titlesec}
\titleformat{\paragraph}
{\normalfont\normalsize\bfseries}{\theparagraph}{1em}{}
\titlespacing*{\paragraph}{0pt}{3.25ex plus 1ex minus .2ex}{1.5ex plus .2ex}

\usepackage{amsmath,amssymb,amsfonts}
\usepackage{amsthm}
\usepackage{algorithm}
\usepackage{algorithmicx}
\usepackage{algpseudocode}
\usepackage{graphicx}
\usepackage{textcomp}
\usepackage{mathtools}
\algdef{SE}[SUBALG]{Indent}{EndIndent}{}{\algorithmicend\ }%
\algtext*{Indent}
\algtext*{EndIndent}
\usepackage{multirow}
\usepackage{mathrsfs}
\usepackage{cleveref}
\usepackage{amsmath}
\DeclareMathOperator*{\argmax}{arg\,max}

\usepackage[tight,footnotesize]{subfigure}

\allowdisplaybreaks

\usepackage{xcolor}
\definecolor{morange}{rgb}{0.8,0.2,0}
\definecolor{mblue}{rgb}{0,0.3,1.0}
\definecolor{mgreen}{rgb}{0.2,0.4,0}

\newcommand{\ipr}[1]{{#1}}
\newcommand{\obdata}{\text{O1\_28B}}

\usepackage{amssymb,amsmath}
\usepackage{xspace}
\usepackage{bm}
\usepackage{bbm}
\usepackage{mathtools}

\renewcommand{\j}{{\mathrm{j}}}
\newcommand{\e}{{\mathrm{e}}}
\newcommand{\set}[1]{{\mathcal{#1}}} % sets
\newcommand{\mat}[1]{{\mathbf{#1}}} % matrices
\renewcommand{\vec}[1]{{\mathbf{#1}}} % vectors

\newcommand{\parens}[1]{{\left(#1\right)}\xspace}

\newcommand{\braces}[1]{{\left\{#1\right\}}\xspace}
\newcommand{\bars}[1]{{\left\vert#1\right\vert}\xspace}

\let\originalleft\left
\let\originalright\right
\renewcommand{\left}{\mathopen{}\mathclose\bgroup\originalleft}
\renewcommand{\right}{\aftergroup\egroup\originalright}

\def\va{{\vec{a}}}

\def\vf{{\vec{f}}}

\def\vh{{\vec{h}}}

\def\vn{{\vec{n}}}

\def\vp{{\vec{p}}}

\def\vw{{\vec{w}}}
\def\vx{{\vec{x}}}
\def\vy{{\vec{y}}}

\def\mF{{\mat{F}}}

\def\mI{{\mat{I}}}

\def\mL{{\mat{L}}}

\def\mW{{\mat{W}}}
\def\mX{{\mat{X}}}

\def\sD{{\set{D}}}

\def\sL{{\set{L}}}

\newcommand{\rma}{\mathrm{a}}

\newcommand{\Na}{N_\rma}

\begin{document}
\bstctlcite{IEEEexample:BSTcontrol}

%%%%%%%%%%%%%%%%%%%%%%%%%%%%%%%%%%%%%%%%%%%%%%%%%%%%%%%%%
% \title{Learning-based Low-overhead Beam Alignment with Channel Power Information in mmWave Systems}
\title{Site-Specific Beam Alignment without Explicit Channel Knowledge via Deep Learning}
%%%%%%%%%%%%%%%%%%%%%%%%%%%%%%%%%%%%%%%%%%%%%%%%%%%%%%%%%

\author{Jong Woo Kwak$^*$,~\IEEEmembership{Member,~IEEE,}
%    Min Soo Sim, In-Woong Kang, Jaedon Park,\\~Chan-Byoung Chae,~\IEEEmembership{Fellow,~IEEE}, and~Robert W. Heath, Jr,~\IEEEmembership{Fellow,~IEEE}%
    Hanju Yoo$^*$,~\IEEEmembership{Member,~IEEE,} \\ Jaeyoung Choi,~\IEEEmembership{Member,~IEEE}, Soomin Ko,~\IEEEmembership{Member,~IEEE},
    Ian P. Roberts,~\IEEEmembership{Member,~IEEE,} and \\
    Chan-Byoung Chae,~\IEEEmembership{Fellow,~IEEE}%
    \thanks{J.~W.~Kwak, H.~Yoo, and C.-B.~Chae are with the School of Integrated Technology, Yonsei University, Seoul, 03722 Korea. J. Choi and S. Ko are with Samsung Electronics, Gyeonggi, 16677 Korea. I.~P.~Roberts is with the Department of Electrical and Computer Engineering at the University of California, Los Angeles, CA, 90095 USA. 
    %Updated: \today.
    }

% <-this % stops a space
}

\markboth{IEEE Transactions on Wireless Communications}%
{Short Title HERE}


\maketitle
\def\thefootnote{*}\footnotetext{Denotes equal contribution. Co-corresponding author: C.-B. Chae and I. P. Roberts}\def\thefootnote{\arabic{footnote}}

% \begin{abstract}

% In this paper, we address the challenge of efficient beam alignment in wireless communications. Although recent studies demonstrate that deep learning-based methods can significantly accelerate site-specific beam alignment by leveraging propagation channel data between the base station (BS) and potential user locations, such datasets are impractical to acquire via exhaustive channel estimation and excessively time-consuming when using ray-tracing simulations. To overcome these limitations, we propose an innovative beam alignment framework that utilizes only noisy beam sweeping measurements, avoiding explicit channel estimation altogether. Our method involves training a model directly with these practically obtainable, noisy measurements, thus bypassing costly and impractical data acquisition processes. Specifically, the proposed approach constructs a dataset from beam sweeping measurements, enabling effective site-specific optimization without explicit knowledge of channel information. Simulation results confirm that our framework achieves beam alignment accuracy and speed comparable to state-of-the-art methods trained on perfect explicit channel datasets, demonstrating remarkable robustness even under significantly noisy measurements.
% \end{abstract}

\begin{abstract}

\textcolor{black}{Although deep learning-based site-specific beam alignment can substantially reduce beam-sweeping overhead, collecting explicit channel state information (CSI) for training remains difficult in practical millimeter-wave systems.
To overcome this limitation, we propose a framework that jointly learns site-specific probing beams and a beam classifier from standard-compliant beam-sweeping power measurements, without requiring explicit CSI.
The key idea is to express the probing codebook as learned combinations of the narrow-beam sweeping codebook and to use random-phase augmentation to construct emulated probing-beam powers from power-only measurements. 
Simulation results show that the proposed method approaches the CSI-aided learned-probing baseline within about 1--2~dB average downlink signal-to-noise ratio. 
With only 8 learned probing beams and top-3 refinement, it achieves near-exhaustive-search performance in the non-line-of-sight scenario, avoiding the need to sweep all 64 narrow beams.
These results indicate that the proposed framework enables practical site-specific beam alignment while relying only on standard-compliant power measurements rather than explicit CSI.}
\end{abstract}


% \begin{center} \bfseries ED-SICS Category: 3-BBND \end{center}
% \fi
\IEEEpeerreviewmaketitle

%%%%%%%%%%%%%%%%%%%%%%%%%%%%%%%%%%%%%%%%%%%%%%%%%%%%%%%%%%%%%%%%%%%%%%%%%%%%%%%%%%
%%%%%%%%%%%%%%%%%%%%%%%%%%%%%%%%%%%%%%%%%%%%%%%%%%%%%%%%%%%%%%%%%%%%%%%%%%%%%%%%%%
%%%%%%%%%%%%%%%%%%%%%%%%%%%%%%%%%%%%%%%%%%%%%%%%%%%%%%%%%%%%%%%%%%%%%%%%%%%%%%%%%%
%%%%%%%%%%%%%%%%%%%%%%%%%%%%%%%%%%%%%%%%%%%%%%%%%%%%%%%%%%%%%%%%%%%%%%%%%%%%%%%%%%
%%%%%%%%%%%%%%%%%%%%%%%%%%%%%%%%%%%%%%%%%%%%%%%%%%%%%%%%%%%%%%%%%%%%%%%%%%%%%%%%%%

\section{Introduction}
\IEEEPARstart{T}{he} vast spectrum available at millimeter-wave (mmWave) frequencies can offer a substantial increase in data rates, essential for mobile networks with ever-growing throughput demands. 
To compensate for the substantial path and penetration losses at these high frequencies, mmWave communication systems typically rely on beamforming with dozens or hundreds of antenna elements to focus signal power into highly directive, narrow beams~\cite{6gmimo,hbf1,hbf2,hbf3,hbf4,tri1,tri2}.
The mmWave systems being rolled out in 5G employ analog beamforming architectures for reduced complexity and power consumption but face noteworthy deployment challenges.
% \textcolor{red}{Such mmWave beamforming systems, including those being rolled out in 5G, have implementation advantages in terms of complexity and power consumption but face noteworthy deployment challenges.} 
Most notably, accurately steering these highly directional beams---especially in mobile scenarios---has proven to be a challenging task in real-world wireless networks, often dubbed the \textit{beam alignment} problem, and has been the focus of extensive research in recent years.

The beam alignment problem pertains to a base station (BS) and user equipment (UE) needing to accurately steer their highly directional transmit and/or receive beams toward one another, since slight beam misalignment can lead to substantial degradation in signal-to-noise ratio (SNR).
Broadly speaking, most beam alignment solutions involve identifying useful beams from a predefined set of candidate narrow beams, called a \textit{beam codebook}, via a series of over-the-air measurements and feedback between a base station (BS) and the UEs~\cite{bmsurveyaccess}.

For instance, the beam alignment framework in 5G relies on beam sweeping \cite{bmsurveyaccess,BMchallengemagazine,bmtutorial}, wherein the BS and UEs exhaustively search through an entire codebook of $N$ candidate narrow beams to find that which maximizes {downlink (DL) SNR}. 
The exhaustive nature of this search can lead to substantial overhead, which worsens as the codebook size $N$ grows large.

{
To reduce the sweeping overhead, hierarchical beam alignment has been widely adopted, where the BS first scans a small set of wide probing beams to obtain a coarse direction and then refines the alignment using narrow beams for data transmission.
Early approaches employed sequential hierarchical search~\cite{amcf,hier2,hier3,hier4}, where an initial wide-beam sweep is followed by narrow child-beam sweeps.
\textcolor{black}{More recently, deep learning-based hierarchical beam alignment has been studied to learn multi-tier probing codebooks and beam predictors for coarse-to-fine search~\cite{yang2024hierarchical}.}
However, hierarchical methods can be susceptible to error propagation due to the lower gain of wide beams and may face scalability challenges in multi-user scenarios since the refinement is performed per-user.

Consequently, direct inference methods have emerged to map probing measurements directly to the optimal narrow beam, often avoiding additional refinement sweeps.
In this paradigm, the BS transmits $K$ probing beams, UEs feed back the measured link-quality metrics, and the optimal narrow beam is inferred from the $N$-beam codebook ($K \ll N$)~\cite{BMchallengemagazine,ethan,alkhateeb_jeff_mag,minsoobeam,sota}.

Traditional compressive-sensing (CS) approaches~\cite{song2018scalable,khordad2023compressive} employ carefully designed sensing matrices (e.g., pseudo-random or Kronecker-structured multi-finger beams) and perform non-negative least squares (NNLS)-based sparse recovery to estimate an angular-domain power profile, from which the dominant angular bin is selected to determine and feed back the best narrow-beam index.
To avoid excessive feedback of raw measurements, these frameworks typically assume that the sparse-recovery step (e.g., NNLS) is carried out at the receiver side (often the UE in downlink beam training), which incurs additional on-device computational complexity.

Alternatively, machine learning (ML) based approaches offer a low-complexity mapping from probing measurements to the optimal beam~\cite{sota,BMchallengemagazine,minsoobeam,ethan,alkhateeb_jeff_mag}.
Standard supervised ML approaches~\cite{yan2020mmrapid,domae2021machine,cousik2021fast} train these classifiers using a \emph{fixed} set of probing beams.
While effective, the data collection phase requires comprehensive probing-beam measurements along with traditional narrow-beam sweeps~\cite{yan2020mmrapid,domae2021machine} or UE position information~\cite{cousik2021fast} for ground-truth labels, which can increase the overhead during training data collection.
Furthermore, measurement-driven frameworks have incorporated explainability and reliability tools to identify informative probing measurements and prune redundant beams, thereby reducing probing overhead~\cite{khan2025digital,khan2025explainable}. 
\textcolor{black}{Recent works have also explored scenario-adaptive meta-learning for probing-based beam alignment~\cite{xu2025samba} and integrated probing-beam pattern selection with beam prediction from RSRP measurements~\cite{xue2025integrated}.}
However, these methods typically rely on predefined/selected probing patterns or scenario-adaptation mechanisms, rather than learning deployable probing beams directly from narrow-beam power measurements without explicit CSI.

As demonstrated in~\cite{ethan}, jointly optimizing site-specific probing beams and the downstream classifier can substantially reduce the required number of probing measurements while maintaining high beam-selection accuracy.
Here, \emph{site-specific} means that the probing codebook and beam selector are trained for a fixed BS deployment and its surrounding environment using measurements from many UE locations in that site. 
By doing so, the model implicitly captures the site geometry (e.g., blockages/reflectors) and the UE spatial distribution, yielding a single site-wide model that generalizes to different UEs within the same site.
Yet, prior approach~\cite{ethan} typically assumes the availability of full explicit channel state information (CSI) to optimize the probing-beam phases, since end-to-end optimization of analog beamforming weights typically requires explicit CSI for backpropagation.

Acquiring explicit over-the-air multiple-input multiple-output (MIMO) CSI for supervised training remains highly challenging in commercial mmWave systems due to high dimensionality, analog hardware constraints, and a lack of phase coherence \cite{heath_phase_coherence, CSI_MIMO_NR, DLMIMO_80211ay}. 
While reinforcement learning (RL) can bypass the need for explicit CSI \cite{RL1, RL2}, it may encounter optimization challenges and slower convergence compared to supervised learning methodologies.
Alternatively, site-specific ray-tracing can generate synthetic CSI datasets \cite{ethan}; however, this approach requires detailed 3D modeling, can be sensitive to environmental mismatches, and may demand continuous manual updates as the physical environment changes.
These practical considerations motivate a beam alignment framework that can be trained seamlessly using only \emph{standard-compliant power measurements}, readily obtainable from existing 5G new radio (NR) beam management signals, e.g., synchronization signal blocks (SSBs) and channel state information reference signals (CSI-RS) power measurements.

To bridge this gap, this work introduces a novel ML-driven beam alignment framework that jointly optimizes both the probing beams and the selection classifier only with the \emph{power measurements}, without requiring \emph{explicit CSI}. 
By leveraging only the received signal power measurements collected during standard beam sweeping (e.g., SSB/CSI-RS), the framework implicitly captures the site-specific propagation environment for fast and accurate alignment. 
The main contributions of this paper are summarized as follows:

\begin{itemize}
  \item \textbf{Joint learning of the probing beams and the beam classifier without explicit CSI:}
  We develop a novel beam alignment framework that jointly learns the probing beams and the classifier directly from noisy received power measurements, eliminating the need for explicit CSI and thereby enabling seamless, standards-compliant data collection.
  \item \textbf{Practicality and robustness:} 
  The proposed architecture is natively compatible with existing 5G NR beam sweeping procedures and exhibits strong robustness against noise, quantization, and feedback imperfections.
  \item \textbf{Competitive performance:} 
  Extensive evaluations on two standard datasets demonstrate that our method achieves high link quality (e.g., SNR) with substantially lower overhead than exhaustive search, while approaching the performance of a CSI-based joint beam-learning method~\cite{ethan}.
\end{itemize}
}

\begin{figure*}[t]
    \centerline{\resizebox{1.9\columnwidth}{!}{\includegraphics{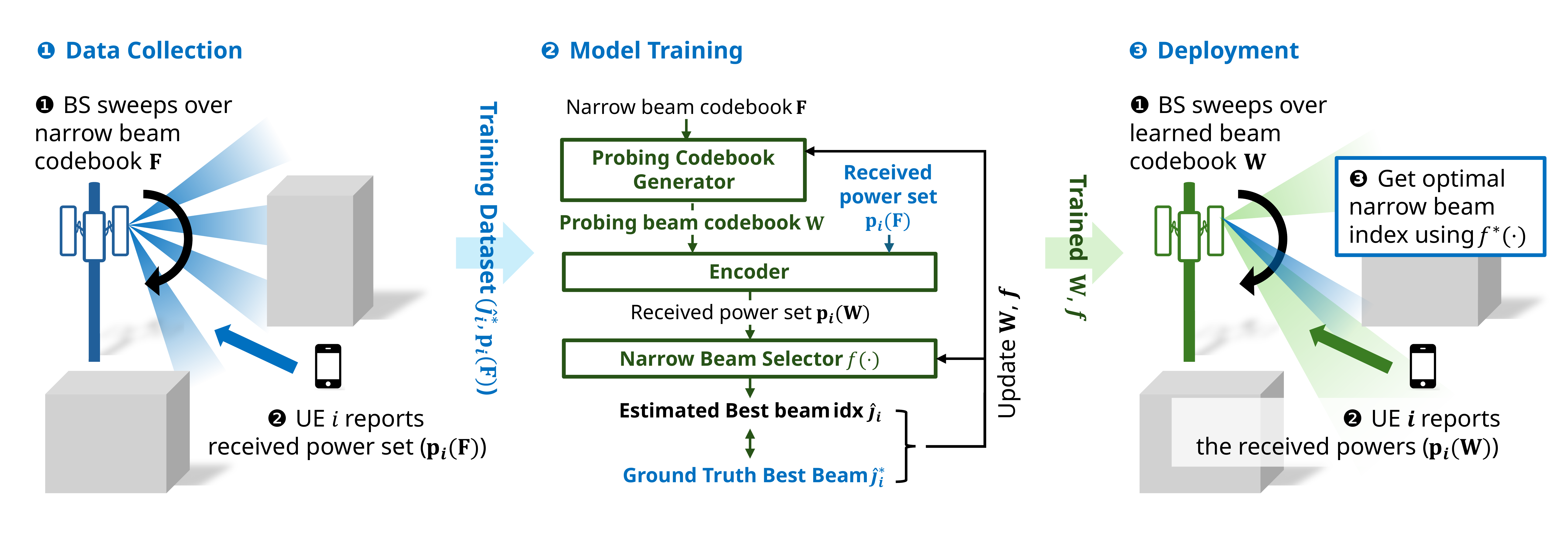}}}
    \caption{An overview of the considered deep learning-based beam alignment framework. Here, only narrow beam power measurements, rather than explicit channel knowledge, are required for model training. Note that 3D-style visualizations are used, although the system employs a ULA and hence assumes 2D beamforming.}
    \label{system_model}
\end{figure*}
{
Note that the key novelty of this work is not merely using received power measurements, but learning the probing beam codebook itself without requiring explicit CSI during training.}

The rest of this paper is organized as follows.  
Section~\ref{Sec.model} presents the system model and formalizes the beam alignment problem.  
Section~\ref{Sec.framework} introduces the proposed beam alignment framework, with an emphasis on training without explicit channel knowledge.  
Section~\ref{Sec.performance_analysis} provides performance evaluation results and compares the proposed approach to existing methods, including those trained with full channel knowledge.  
% Section~\ref{Sec.standards} discusses how the proposed measurement-driven beam alignment framework can be incorporated into current and future standards with minimal changes to existing beam management procedures.
Finally, Section~\ref{Sec.conclusion} concludes the paper.

We use the following notation in this paper.
$\mathbf{A}$ denotes a matrix, $\mathbf{a}$ denotes a column vector, and $a$ denotes a scalar. 
$[\mathbf{A}]_{i,j}$ and $[\mathbf{a}]_{i}$ are the $(i,j)$-th element of $\mathbf{A}$ and the $i$-th element of $\mathbf{a}$, respectively. 
$(\cdot)^\top$ and $(\cdot)^*$ denote the transpose and Hermitian transpose, respectively. $|a|$ is the absolute value of scalar $a$.
$|\mathbf{A}|$ is a matrix whose $(i,j)$-th element is $|[\mathbf{A}]_{i,j}|$, and $|\mathbf{a}|$ is a vector whose $i$-th element is $|[\mathbf{a}]_{i}|$. 
We denote element-wise square and element-wise square-root operations as $(\cdot)^{\circ 2}$ and $(\cdot)^{\circ 1/2}$, respectively.

\begin{figure*}[t]
	\centerline{\resizebox{1.8\columnwidth}{!}{\includegraphics{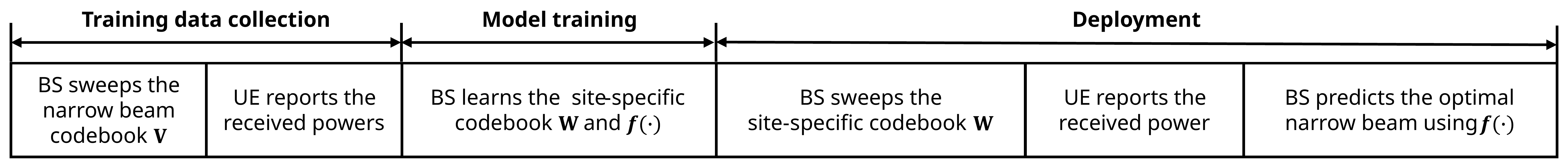}}}
	\caption{The complete timeline of the proposed beam alignment procedure, spanning from training data collection to deployment.}
	\label{timeline}
\end{figure*}

\section{System Model and Problem Formulation}
\label{Sec.model}

Consider a mmWave BS that aims to establish a link with nearby UEs it intends to serve via beam alignment.  
For simplicity, we assume that the UEs are single-antenna devices and that the BS is equipped with a half-wavelength uniform linear array (ULA) comprising $\Na$ antenna elements.  
Note that this assumption is made purely for modeling purposes; the proposed method can be readily extended to other settings.
As such, the antenna array response of the BS in some azimuth $\theta$ can be expressed as
$\va\parens{\theta} \!=\! [1, \e^{\j\pi\!\sin\theta},\e^{\j2\pi\!\sin\theta},\dots,\e^{\j(\Na-1)\pi\!\sin\theta}]^\top$.
The DL channel vector from the BS to a given UE is then modeled as 
\begin{align}
\label{mmWavechannelmodel}
\vh &= \sum_{\ell = 1}^{L} \alpha_{\ell} \va(\theta_{\ell}) \in \mathbb{C}^{\Na \times 1},
\end{align}
where $\theta_\ell$ is the angle-of-departure (AoD) of the $\ell$-th path from the BS to the UE, $\alpha_\ell$ is the complex gain of the $\ell$-th path, and $L$ is the total number of multipath components.

The BS employs beamforming using a vector of weights $\vf\in\mathbb{C}^{\Na\times 1}$, which we assume is realized with analog phase shifters~\cite{analog_beamforming}, meaning $\vf$ must be of the form
\begin{align}
\vf = [\e^{\j\phi_1},\e^{\j\phi_2},\cdots,\e^{\j\phi_{\Na}}]^\top.
\label{unit-modulus}
\end{align}
When the BS transmits with a beam $\vf$, the received symbol at the $i$-th UE is
\begin{align}
y_i(\vf) = \sqrt{P} \vh_i^* \vf + n_i,
\end{align}
where $\vh_i$ is the DL channel from the BS to the $i$-th user, $P$ is the BS transmit power, and $n_i$ is zero-mean additive Gaussian noise with variance $\sigma^2$.
Consequently, the DL signal-to-noise ratio (SNR) at the $i$-th UE can be expressed as
\begin{align}
\label{DLSNR}
\mathsf{SNR}_i(\vf) = \frac{P |\vh_i^*\mathbf{f}|^2}{\sigma^2}.
\end{align}

During DL data transmission, it is assumed that the BS beamforming vector $\vf$ is chosen from the \textit{narrow beam} codebook matrix $\mF$, where $\vf_{j}$ is the $j$-th narrow beam as follows: 
\begin{align}
\mF = 
\begin{bmatrix}
\vf_1 & \vf_2 & \cdots & \vf_{N_\mF}
\end{bmatrix}
\in \mathbb{C}^{\Na \times N_\mF}.
\end{align}
Simply put, $\vf$ must be equal to one of the $N_{\mF}$ columns of the matrix $\mF$ when serving data to any given user.
The optimal narrow beam which delivers maximum SNR to the $i$-th user can then be expressed as $\vf_{j_i^\star}$, where the optimal beam index $j_i^\star$ is defined as
\begin{align} \label{eq:beam-selection}
j_i^\star = \argmax_{j \in \braces{1,\dots,N_\mF}} \ \bars{\vh_i^* \vf_j}^2.
\end{align}

{Roughly speaking, conventional beam alignment identifies the optimal narrow beam $\vf_{j_i^\star}$ for each user via an exhaustive sweep of the narrow-beam codebook $\mF$~\ipr{~\cite{bmsurveyaccess}}. 
During this sweep, the BS transmits reference signals using each beam in $\mF$, and the $i$-th UE measures the received power of every beam, yielding the measurement vector
\begin{align}
	\vp_i(\mF) = \bars{\vy_i(\mF)}^{\circ 2} = 
	\begin{bmatrix}
		\bars{y_i(\vf_1)}^2 & \cdots & \bars{y_i(\vf_{N_\mF})}^2
	\end{bmatrix}.
\end{align}
The UE then feeds back either the full vector $\vp_i(\mF)$ or, more commonly, the index of its strongest beam $j_i^\star$ (and possibly its associated power), which the BS uses for beam selection.}

\begin{figure*}[t]
	\centerline{\resizebox{1.8\columnwidth}{!}{\includegraphics{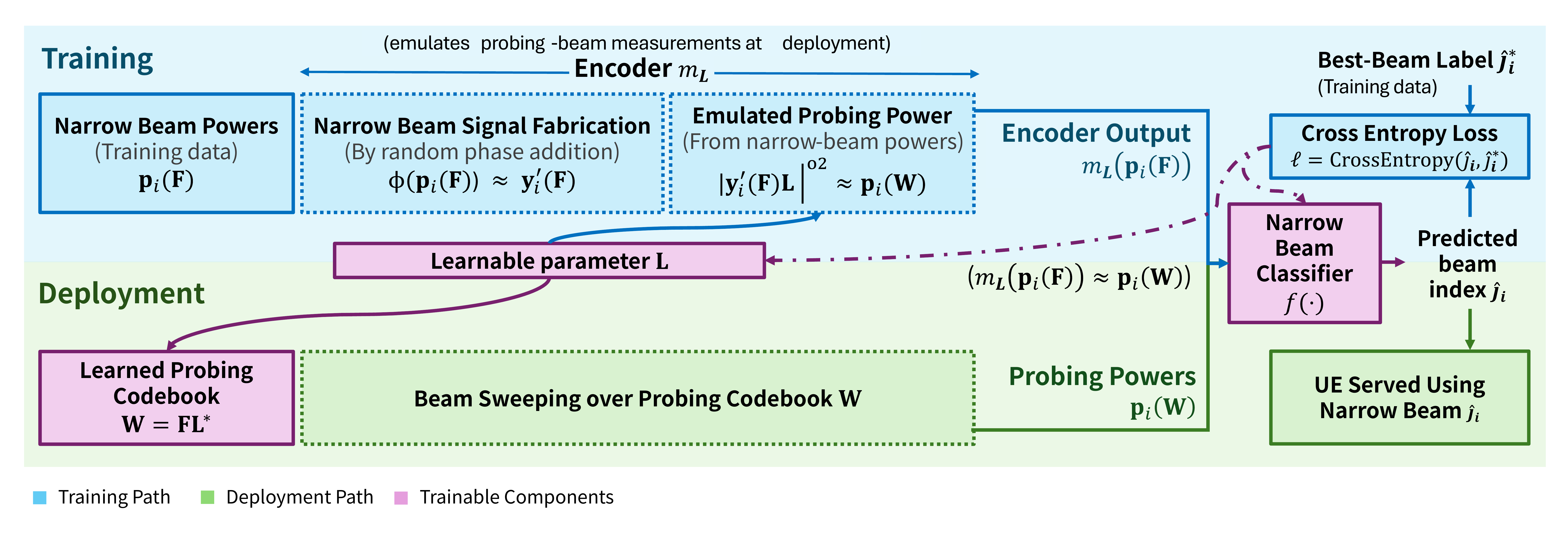}}}
\caption{
\textcolor{black}{
Overall architecture and training-deployment alignment of the proposed framework. 
The encoder $m_{\mathbf L}$ maps narrow-beam powers $\mathbf p_i(\mathbf F)$ to emulated probing-beam powers for classifier training, while the same $\mathbf L$ defines the deployment-time probing codebook $\mathbf W=\mathbf F\mathbf L^\star$. 
At deployment, the classifier directly uses the measured probing powers $\mathbf p_i(\mathbf W)$.
}
}
	\label{components}
\end{figure*}

{
The main drawback of exhaustive narrow-beam sweeping is its high overhead, which grows with the array size and codebook resolution.
To reduce this overhead, following~\cite{ethan}, we consider a two-stage direct inference beam alignment framework in which the BS sweeps a smaller probing codebook
$\mW\in\mathbb{C}^{\Na\times N_\mW}$ with $N_\mW\ll N_\mF$ to estimate the best narrow beam.
More specifically, $\mW$ consists of $N_\mW \ll N_\mF$ probing beams as \begin{align}
	\mW = 
	\begin{bmatrix}
		\vw_1 & \vw_2 & \cdots & \vw_{N_\mW}
	\end{bmatrix}
	\in 
	\mathbb{C}^{\Na \times N_\mW}.
\end{align}
The collection of received symbols at the $i$-th UE upon sweeping the probing beams $\mW$ is then
\begin{align}
	\vy_i(\mW)
	= \sqrt{P} \vh_i^* \mW + \vn_i
	\in \mathbb{C}^{1 \times N_\mW},
\label{eq:raw_received}
\end{align}
where $\vn_i$ is a noise vector with length $N_{\mW}$.
Then the $i$-th UE measures and feeds back the received powers
\begin{align}
\vp_i(\mW)=\bars{\vy_i(\mW)}^{\circ 2}
=\begin{bmatrix}
\bars{y_i(\vw_1)}^2 & \cdots & \bars{y_i(\vw_{N_\mW})}^2
\end{bmatrix}.
\label{eq:piw}
\end{align}
Given $\vp_i(\mW)$, a beam selector $f(\cdot)$ predicts the UE's best narrow-beam index $j_i^\star$.
This framework operates in two stages:
\begin{itemize}
\item \emph{Training data collection and offline training:} The BS intermittently collects site-specific training data and trains $\mW$ and $f(\cdot)$ offline for the target site. This procedure is performed once per site, and repeated only when model updates are required.
\item \emph{Deployment (beam alignment):} The BS sweeps only the learned probing beams in $\mW$, each UE reports the corresponding probing powers, and the BS selects the serving narrow beam using $f(\cdot)$. This replaces conventional exhaustive search-based beam alignment.
\end{itemize}
We assume quasi-static channels during both the training-data collection and the deployment stages, consistent with conventional beam alignment procedures. For mobile users, beam alignment is re-triggered as needed via standard beam management, and the proposed method reduces the per-alignment sweeping overhead by using a small probing codebook.

\section{Proposed Beam Alignment Framework}
\label{Sec.framework}

The key design problem is to learn, for a given deployment site, (i) a probing codebook $\mW$ and (ii) a beam selector $f(\cdot)$
that enable accurate narrow-beam selection using only $K=N_\mW$ probing measurements per UE.
Prior site-specific probing-beam learning methods (e.g.,~\cite{ethan}) typically rely on large site-specific explicit-CSI training datasets to optimize $\mW$, and often assume that the UE feeds back phase-coherent complex measurements $\vy_i(\mW)$, rather than power-only measurements $\vp_i(\mW)$, as input to the beam selector.
However, practical 5G mmWave beam management primarily exposes phaseless link-quality measurements such as reference signal received power (RSRP), making explicit-CSI-based methods less applicable.

Motivated by this gap, our framework learns $\mW$ and $f(\cdot)$ using only received-power measurements collected via standard-compliant beam sweeping.
Such data can be obtained directly from operational networks without explicit CSI, reducing the cost of training-data acquisition and enabling periodic model refresh as the environment evolves.
The overall procedure is illustrated in Fig.~\ref{system_model} and~\ref{timeline}.
In the following, we detail the framework from training-data collection to offline training and deployment operation.
}

\subsection{Data Collection via Narrow Beam Sweeping}
During our proposed training data collection phase, it is assumed that the BS executes conventional beam alignment using the narrow beam codebook $\mF$ and all UEs across the site subsequently report back their received power measurements $\braces{\vp_i(\mF)}$, from which the indices of the strongest narrow beams $\{\hat{j}_i^\star\}$ can be inferred. 
It is worth noting that $\hat{j}_i^\star$ is the \textit{estimated} optimal narrow beam index for the $i$-th UE in the presence of noise, whereas prior work~\cite{ethan} assumes perfect knowledge of the true label $j_i^\star$ {as well as perfect CSI}.
The BS collects $U$ users' narrow beam measurements to populate a training dataset $\sD$ as
\begin{align}
\sD = \braces{\vp_1(\mF),\vp_2(\mF),\dots,\vp_U(\mF)}
\end{align} 
with corresponding labels $\{\hat{j}_1^\star,\hat{j}_2^\star,\dots,\hat{j}_U^\star\}$. 

{Note that the training data are acquired during the conventional narrow-beam sweeping procedure; hence, no additional beam-sweeping stage is required solely for data collection.
The only extra cost is UE feedback: reporting the received powers of the swept narrow beams (instead of only the best-beam index).
This full-power feedback is needed only once for initial data collection and model training, and thereafter only intermittently when model updates are necessary (e.g., long-term changes in the site geometry or shifts in the UE spatial distribution).
To further reduce the feedback overhead, each UE may report power measurements for only the top-$n$ strongest narrow beams, potentially with coarse quantization.
As shown in Section~\ref{Sec.performance_analysis}, the proposed method remains effective under such reduced-feedback settings.}

{

\begin{figure*}[t]
	\centerline{\resizebox{1.7\columnwidth}{!}{\includegraphics{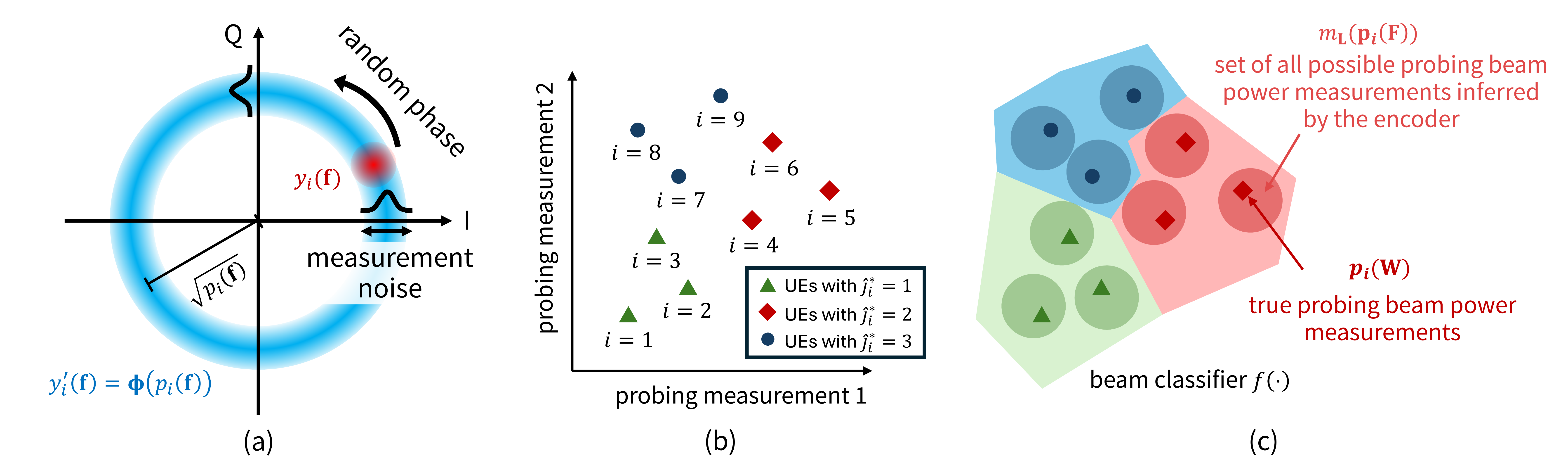}}}
     \caption{{Illustration of (a) the random-phase fabrication $y_i'(\vf)=\Phi(p_i(\vf))$ from a reported narrow-beam power $p_i(\vf)=|y_i(\vf)|^2$; (b) probing-measurement space with UEs labeled by their best-beam indices $\hat{j}_i^\star$; and (c) the learned decision regions of the beam classifier $f(\cdot)$, where the encoder output $m_\mL(\vp_i(\mF))$ is the encoded probing-power representation used during training, and the true probing measurements $\vp_i(\mW)$ correspond to one realization at deployment.}}
	\label{augmentation}
\end{figure*}

\subsection{Model Architecture and Training}

We now describe how our ML model uses the collected narrow-beam power measurements $\sD$ to learn (i) a site-specific probing codebook $\mW$ and (ii) a beam selector $f(\cdot)$.
Fig.~\ref{components} summarizes the overall architecture.
A key requirement is that the input to $f(\cdot)$ must be consistent between training and deployment:
during deployment, $f(\cdot)$ takes as input the \emph{probing-beam power} measurements $\vp_i(\mW)$.
However, during training we only have access to the narrow-beam sweeping powers $\vp_i(\mF)$.
Thus, we introduce an encoder $m_\mL(\cdot)$ with a parameter $\mL$ that maps $\vp_i(\mF)$ to an \emph{emulated probing-power} representation,
\begin{align}
m_\mL(\vp_i(\mF)) \approx \vp_i(\mW),
\label{encoder}
\end{align}
and use $m_\mL(\vp_i(\mF))$ as the input to $f(\cdot)$ during training.
The question that remains is how to design the probing codebook $\mW$ and the corresponding encoder $m_\mL(\cdot)$ to enable the approximation in \eqref{encoder}.

%\subsubsection{Constructing Probing Beams from the Narrow-Beam Codebook}
Since our training data are obtained by sweeping the narrow-beam codebook $\mF$, we construct probing beams as combinations of narrow beams.
Specifically, we parameterize the probing codebook as
\begin{align}
  \mW = \mF\mL,
  \label{wglf}
\end{align}
where $\mL \in \mathbb{C}^{N_\mF \times N_\mW}$ is a learnable parameter.

This linear form is motivated by the corresponding relationship between the received \emph{complex} measurements.
From \eqref{eq:raw_received}, sweeping $\mF$ yields
\begin{align}
  \vy_i(\mF) = \sqrt{P}\vh_i^*\mF + \vn'_i,
  \label{yF}
\end{align}
where $\vn'_i$ is a noise vector with length $N_\mF$.
If the probing codebook satisfies \eqref{wglf}, then sweeping $\mW$ gives
\begin{align}
  \vy_i(\mW)
  &= \sqrt{P}\vh_i^*\mW + \vn_i \notag\\
  &= \sqrt{P}\vh_i^*\mF\mL + \vn_i.
  \label{yiwglf}
\end{align}
Therefore, multiplying the narrow-beam measurement vector by the same $\mL$ yields
\begin{align}
  \vy_i(\mF)\mL
  = \sqrt{P}\vh_i^*\mF\mL + \vn'_i\mL
  \approx \vy_i(\mW),
  \label{encoder2}
\end{align}
assuming $\mL$ does not substantially change the noise distribution and with modest measurement SNR.
{
This assumption is reasonable in our setting because $\mL$ is learned end-to-end to maximize the downstream beam-classification performance. Since $\mL$ jointly determines both the probing beam shapes $\mW=\mF\mL$ and the effective noise term $\vn'_i\mL$, the training objective implicitly discourages solutions that overly distort or amplify noise, as such choices would create a mismatch between the encoder output and the deployment-time probing measurements and thereby degrade classification accuracy.
}

%\subsubsection{Training-Time Emulation of Probing Powers from Narrow-Beam Powers}
If phase-coherent complex measurements $\vy_i(\mF)$ were available during training, then \eqref{encoder2} suggests a natural construction: apply the same linear combiner $\mL$ and then take magnitudes, i.e.,
$m_\mL(\vy_i(\mF)) = |\vy_i(\mF)\mL|^{\circ 2}$.
In practice, however, $\vy_i(\mF)$ is unknown since the training data contain only power measurements $\vp_i(\mF)=|\vy_i(\mF)|^{\circ 2}$.

Instead, we apply random phase addition to generate \textit{fabricated} complex measurement vector $\vy_i'(\mF)$ from $\vp_i(\mF)$.
We introduce a random transformation $\Phi(\cdot)$ on a vector $\vx = [x_1,x_2,\dots,x_M]$ with real, non-negative entries:
\begin{align}
\Phi(\vx) 
= [\sqrt{x_1} \e^{\j{\theta}_1},\sqrt{x_2} \e^{\j{\theta}_2},\dots,\sqrt{x_M} \e^{\j{\theta}_M}],
\label{Tx}
\end{align}
where $\theta_i \sim \mathsf{Unif}[0,2\pi)$ are i.i.d.
{Equivalently, for a scalar $x\ge 0$, we write $\Phi(x)\triangleq \sqrt{x}\e^{\j\theta}$ with $\theta\sim\mathsf{Unif}[0,2\pi)$.}
We form a fabricated complex narrow-beam measurement as
\begin{align}
  \vy_i'(\mF) = \Phi(\vp_i(\mF)).
\end{align}
% Any realization of $\vy_i'(\mF)$ preserves the magnitudes implied by $\vp_i(\mF)$ while assigning random phases.
% The true complex measurements $\vy_i(\mF)$ correspond to one (unknown) realization in this set.
{The key idea is that a power report $p_i(\vf)=|y_i(\vf)|^{2}$ reveals only the magnitude of the received symbol while its phase is unobserved. 
Hence, the true complex symbol $y_i(\vf)$ could be any point on the circle of radius $\sqrt{p_i(\vf)}$ in the complex plane. 
% To train a model that operates on complex-valued measurements despite having only power data, we randomize this unknown phase during training by sampling a phase uniformly at random and forming fabricated complex inputs $\vy_i'(\mF)=\Phi(\vp_i(\mF))$. 
Since the actual received signal corresponds to one (unknown) realization within this circle, training across many such realizations makes the learned model compatible with the real complex measurements encountered at deployment.
\textcolor{black}{
Note that the uniform phases in $\Phi(\cdot)$ are used as a support-covering augmentation rather than as a physical phase distribution model, since the true $\vy_i(\mF)$ belongs to the set of complex responses consistent with the measured powers $\vp_i(\mF)$.
}

Fig.~\ref{augmentation}(a) visualizes this geometry. 
For notational convenience, for any beamforming vector $\vf$, we define the scalar power measurement
$p_i(\vf)\triangleq |y_i(\vf)|^2$ and the corresponding fabricated complex symbol
$y_i'(\vf)\triangleq \Phi\!\bigl(p_i(\vf)\bigr)$.
Across random phase realizations, $y_i'(\vf)$ lies on the circle of radius $\sqrt{p_i(\vf)}$ in the complex plane, while the actual received symbol $y_i(\vf)$ corresponds to one (unknown) point on the same circle. 
UE measurement noise perturbs the reported power and thus the radius, producing the annular scatter in Fig.~\ref{augmentation}(a); under AWGN, the resulting magnitudes exhibit Rice-like (Rician) statistics.
}

%\subsubsection{Encoder Used for End-to-End Training}
Combining the fabricated complex measurements with the linear mapping in \eqref{encoder2}, we define the training-time encoder output as
\begin{align}
  m_\mL(\vp_i(\mF))
  = \left|\vy_i'(\mF)\mL\right|^{\circ 2}
  = \left|\Phi\!\left(\vp_i(\mF)\right)\mL\right|^{\circ 2}.
  \label{augmented_encoder}
\end{align}
We use $m_\mL(\vp_i(\mF))$ as the input to the beam selector $f(\cdot)$ during training.
% Note that the deployment-time probing powers $\vp_i(\mW)$ correspond to one possible realization of \eqref{augmented_encoder} (with the unknown true phases), and repeatedly resampling $\Phi(\cdot)$ during training encourages $f(\cdot)$ to perform well on such realizations.

Thus, we jointly optimize $\mL$ and $f(\cdot)$ by maximizing the probability of predicting the reported best-beam label $\hat{j}_i^\star$ from the encoded input:
{
\begin{align}
\max_{\mL,f(\cdot)} \ \ 
& \mathbb{E}_{i, \vy'_i \sim \Phi(\vp_i(\mF))}\!\left[\mathbb{P}\!\left(f\!\left(m_\mL(\vp_i(\mF))\right)=\hat{j}_i^\star\right)\right] \notag\\
\text{s.t.}\ \ 
& m_\mL(\vp_i(\mF)) \triangleq \left|\vy'_i\,\mL\right|^{\circ 2}, \quad \vy'_i \sim \Phi(\vp_i(\mF)).
\end{align}
Here, the beam classifier $f(\cdot)$ is trained to predict the best beam for every realization of $m_\mL(\vp_i(\mF))$ and UE $i$.
Thus, the trained classifier $f^\star(\cdot)$ can predict the best narrow beam index $\hat{j}^\star_i$ using $\vp_i(\mW)$ directly.}
}

We illustrate the relationship between the reported probing beam power measurements $\vp_i(\mW)$, the encoder output $m_\mL(\vp_i(\mF))$, and the learned beam selector $f(\cdot)$ in Fig.~\ref{augmentation}(b)--(c). 
In Fig.~\ref{augmentation}(b), the probing beam power measurements $\vp_i(\mW)$ for the $i$-th UE are shown using distinct colors, each representing a different optimal narrow beam index. In this example, the probing beam vector is two-dimensional ($\dim(\vp_i(\mW))=2$) for illustration.
During the training process, the encoder $m_\mL(\cdot)$ takes as input the collected power measurements $\vp_i(\mF)$, which are labeled with their respective optimal narrow beam indices $\hat{j}_i^\star$. Due to the encoder’s inherent randomness, it generates multiple possible realizations for each training sample across training epochs.
Fig.~\ref{augmentation}(c) illustrates these realizations as circles, where each circle represents the set of possible encoder outputs corresponding to a single encoder input $\vp_i(\mF)$. The beam selector $f(\cdot)$ is then trained to correctly identify the optimal narrow beam index $\hat{j}_i^\star$ for all such realizations. By doing so, it establishes decision boundaries separating the regions associated with different optimal narrow beam indices. 
Since the actual probing beam measurements $\vp_i(\mW)$ represent one such possible encoder output realization, the trained beam selector $f(\cdot)$ can directly classify them to predict the optimal narrow beam index.

\begin{algorithm}[t]
	\caption{Updating $\mathbf{L}$ under the unit modulus constraint}
	\begin{algorithmic}[1]
		\State Initialize $\mathbf{L}_0$ randomly
		\For {$t=0,1,\ldots$}
		\State Update $\mathbf{L}_t$ $\to$ $\mathbf{L}^{'}_t$ using Adam optimizer
				\State $\mW^{'}=\mF\mL^{'}_t$
		\State $\mW^{'}_{\mathsf{nor}}=\mW^{'}/|\mW^{'}|$  
		\State \textbf{Solve} $\mW^{'}_{\mathsf{nor}}=\mF\mX$:
		\Indent \If {$N_{\mF} \leq \Na$}
		\State$\mX =\mF^{\dag}\mW^{'}_{\mathsf{nor}}$ 
		\Else 
		\State $\mX =\mF^{\dag}\mW^{'}_{\mathsf{nor}}+\underbrace{(\mI_{N_{\mF}}-\mF^{\dag}\mF)\mL^{'}_t}_{\text{projection of }\mL^{'}_t \text{onto ker}(\mF) }$
		\EndIf
		\EndIndent  
		\State $\mL_{t+1}=\mX$
								\EndFor 
	\end{algorithmic}
	\label{alg:proj_grad_descent}
\end{algorithm}
Recall that, in optimizing $\mL$, there is the need to ensure that the probing beam codebook $\mW = \mF\mL$ satisfies the constant modulus constraint \eqref{unit-modulus}.
To address this, we use projected gradient descent during training. 
For a given narrow beam codebook $\mF$, let us denote the set of all possible matrices $\mL$ whose product $\mF\mL$ has unit magnitude entries by
\begin{align}
	\label{feasibleL}
	\mathcal{L} = \braces{ \mL \in \mathbb{C}^{N_\mF \times N_\mW} \, : \, |[\mF\mL]_{u,v}| = 1 \ \forall \ u,v }.
\end{align}
Then, let $\mL_t$ denote the weights of $\mL$ at the $t$-th epoch during training, and let $\mL'_t$ be the updated weights given by the optimizer during the joint training of $\mL$ and $f(\cdot)$.
To ensure the constant modulus constraint \eqref{unit-modulus} is met, we project $\mL'_t$ onto the set $\sL$.
This is done by first computing $\mW' = \mF\mL'_t$ and then normalizing each element of $\mW'$ to have unit magnitude via $\mW'_{\mathsf{nor}}=\mW' \oslash |\mW'|$. 
We find the updated weights $\mL_{t+1}$ for the $(t+1)$-th epoch by solving $\mW'_{\mathsf{nor}} =\mF\mL_{t+1}$ via least-squares.
The adopted projection method is summarized in Algorithm~\ref{alg:proj_grad_descent}. 
Note that when $N_{\mF}>N_a$, we choose the solution that has the minimum distance from $\mL^{'}_t$, among the infinite number of solutions.

\subsection{Deployment Operation}
After training, let us denote by $\mL^\star$ and $f^\star(\cdot)$ the optimized encoder $\mL$ and beam selector function $f(\cdot)$.
Then, the corresponding probing beam codebook can be constructed as $\mW = \mF\mL^\star$, which the BS then uses to take DL beam alignment measurements $\vp_i(\mW)$ across all users, as described in \eqref{eq:piw}.
By virtue of our aforementioned training procedure, the beam selector $f^\star(\cdot)$ can readily infer the optimal narrow beam index $j_i^\star$ for the $i$-th UE from its reported beam alignment measurements $\vp_i(\mW)$.
{To enhance reliability, the BS may optionally perform a top-$k$ refinement step: instead of directly using the classifier’s most likely beam, it sweeps the $k$ most probable narrow-beam candidates per UE and selects the one with the highest measured received SNR based on UE feedback. In Section~\ref{Sec.performance_analysis}, we report results both with and without this top-$k$ refinement.}

Fig.~\ref{components} and Table~\ref{tab:sig} summarize the key components and signaling flow during both the training and deployment stages.

\begin{table}[t]
\caption{Signaling summary (training and deployment)}
\label{tab:sig}
\centering
\begin{tabular}{p{0.22\linewidth}p{0.72\linewidth}}
\toprule
Training & {BS sweeps all $N_{\mF}$ CSI-RS ports; UE reports the top-$n$ RSRP values, quantized with a step size of $\delta$ dB; BS forms dataset $\sD$ and trains $(\mL,f)$} \\
Deployment & {BS sweeps $N_\mW$ learned probing beams (SSB/CSI-RS); UE reports $N_\mW$ RSRP; BS infers top-$k$ narrow beams via $f(\cdot)$ and optionally refines by sweeping those $k$} \\
\bottomrule
\end{tabular}
\end{table}

\subsection{Implementation Details}

\begin{table}[t]
\caption{Neural network architecture and training hyperparameters}
\label{tab:nn}
\centering
\begin{tabular}{ll}
\toprule
\multicolumn{2}{c}{\textbf{Probing beam learning}} \\
\midrule
Input & $N_{\mW}$-dim received power vector $\vp_i(\mW)$ \\
Preprocessing & Random-phase encoder $\Phi(\cdot)$ (Eq.~\eqref{Tx}) \\
Beam projection & Projected gradients (Alg.~\ref{alg:proj_grad_descent}) \\
Beam power computation & Magnitude squared ($|\cdot|^2$) \\
\midrule
\multicolumn{2}{c}{\textbf{Beam selection classifier}} \\
\midrule
Hidden layer 1 & Dense($2N_{\mW}$), ReLU \\
Hidden layer 2 & Dense($3N_{\mW}$), ReLU \\
Output layer & Dense($N_{\mF}$), Softmax (beam index prediction) \\
\midrule
\multicolumn{2}{c}{\textbf{Training hyperparameters}} \\
\midrule
Loss & Cross-entropy \\
Optimizer & Adam ($\eta=10^{-2}$, $\beta_1=0.9$, $\beta_2=0.999$) \\
Batch size / Epochs & 500 / 100 \\
\bottomrule
\end{tabular}
\end{table}

To realize our envisioned ML-based beam alignment solution, we adopt a complex-valued neural network (NN) architecture proposed in~\cite{alkhateeb1, ethan}. The narrow beam selector $f(\cdot)$ is implemented as a NN with two hidden layers with $2N_{\mW}$ and $3N_{\mW}$ neurons respectively, an output layer with $N_{\mF}$ neurons, and rectified linear unit (ReLU) activation. Table~\ref{tab:nn} summarizes our model architecture.

We used cross-entropy loss to maximize the narrow beam prediction accuracy to jointly train the encoder/constructor $\mL$ and the beam selector $f(\cdot)$.
Specifically, let $\hat{j}_i^\star$ be the reported optimal narrow beam index for the $i$-th UE and let $\mathbf{q}_i \in \mathbb{R}^{N_\mF}$ denote the model’s output probability over the $N_\mF$ narrow beams. Since we use a one-hot representation for the labels, the ground-truth vector $\mathbf{y}_i \in \{0,1\}^{N_\mF}$ has all zeros except for a single one at the index corresponding to $\hat{j}_i^\star$. The cross-entropy loss is defined as:
\begin{align}
    \mathcal{L} = -\sum_{i=1}^{U} \sum_{j=1}^{N_\mF} [\mathbf{y}_i]_j \log\bigl([\mathbf{q}_i]_j\bigr) = -\log\bigl([\mathbf{q}_i]_{\hat{j}_i^\star}\bigr),
\end{align}
where $U$ denotes the number of UEs and $[\mathbf{y}_i]_j$ and $[\mathbf{q}_i]_j$ represent $j$-th element of the one-hot label and predicted probability vector, respectively. Since only the correct class contributes to the sum (due to the one-hot nature of $\mathbf{y}_i$), the cross-entropy loss simplifies to the negative logarithm of the predicted probability assigned to the correct class. Minimizing this loss encourages the model to assign high probability to the correct narrow beam index.

\begin{figure}[t]
	\centerline{\resizebox{0.7\columnwidth}{!}{\includegraphics{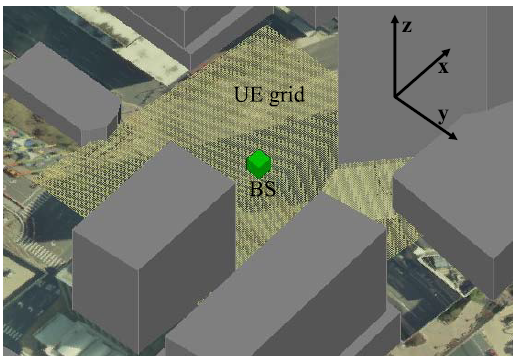}}}
	\caption{The Rosslyn environment, consisting mostly LOS UEs.}
	\label{rosslyn}
\end{figure}

\begin{figure}[t]
	\centerline{\resizebox{0.8\columnwidth}{!}{\includegraphics{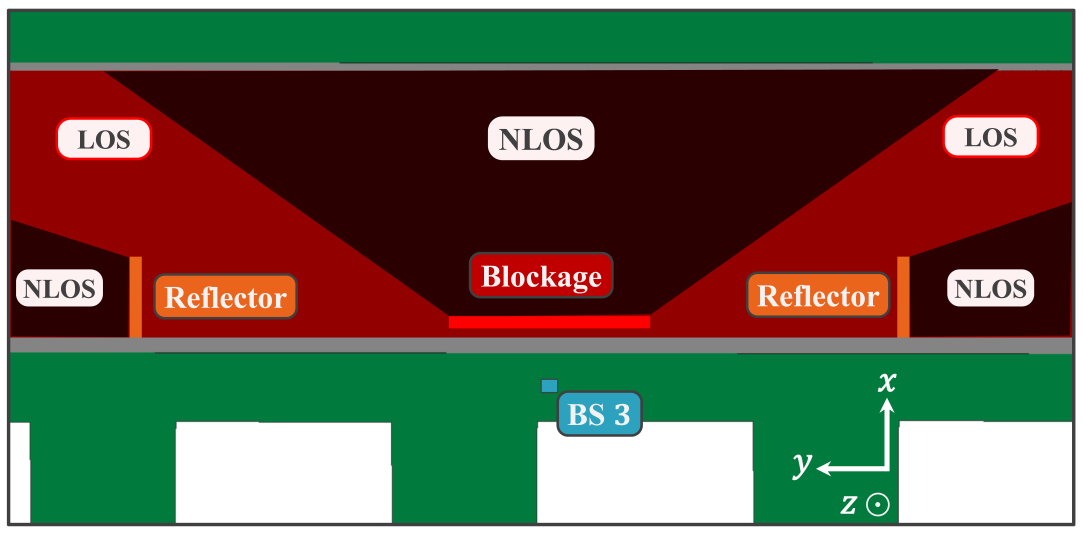}}}
	\caption{The DeepMIMO $\text{O1\_28B}$ environment, containing both LOS and NLOS UEs.}
	\label{o128b}
\end{figure}

\subsection{Datasets and Simulation Setup}
{
For training and evaluation, we utilized two ray-tracing-based channel datasets: the Rosslyn dataset~\cite{rosslynconf} and the DeepMIMO $\text{O1\_28B}$ dataset~\cite{deepmimo}. 
Each dataset provides ray-traced multipath components between the BS and each UE location, including per-path AoDs and complex path gains.
Using these ray-traced paths, we synthesize the narrow-beam power/RSRP measurements used for training and compute the DL SNR used for deployment-time evaluation by applying \eqref{mmWavechannelmodel}--\eqref{DLSNR}, with the BS transmit power and noise power set according to the simulation parameters.
We emphasize that ray-tracing is used here only to generate power measurements for controlled evaluation; in practical deployments, these simulated measurements can be directly replaced by standard-compliant narrow-beam measurements readily available in current 5G NR beam management procedures.
}

\noindent{\textbf{Rosslyn Dataset (LOS).}}
Rosslyn dataset, introduced in~\cite{rosslynconf}, represents a scenario with predominantly line-of-sight (LOS) UEs. The environment features a single BS and UEs distributed across downtown Rosslyn, Virginia, USA, as shown in Fig.~\ref{rosslyn}. This dataset includes 73,884 uniformly spaced UE locations, with a spacing of 0.35 meters between them. The carrier frequency is set to 28 GHz.

\noindent{\textbf{DeepMIMO $\text{O1\_28B}$ Dataset (LOS+NLOS).}}
To evaluate performance in a more challenging non-line-of-sight (NLOS) scenario, we adopted the DeepMIMO $\text{O1\_28B}$ dataset~\cite{deepmimo, Remcom}. In this environment, blockages and reflectors, as depicted in Fig.~\ref{o128b}, result in a significant portion of UEs being in NLOS conditions. The dataset includes 497,931 uniformly spaced UE locations, each separated by 0.2 meters. The carrier frequency is also set to 28 GHz.

For both datasets, the BS is modeled with a ULA of 64 antenna elements aligned along the $y$-axis, and each UE is equipped with a single omnidirectional antenna. Both the BS and UEs utilize omnidirectional antenna elements. Additional simulation parameters used for dataset generation are summarized in Table~\ref{tab:simulation_parameters}.

\begin{table}[t]
\centering
\caption{Dataset and simulation parameters}
\label{tab:simulation_parameters}
\begin{tabular}{ll}
\toprule
\textbf{Parameter} & \textbf{Value} \\
\midrule
BS antenna & \makecell[l]{$64 \times 1$ ULA \\ with omnidirectional elements} \\
UE antenna & Single omnidirectional element \\
{Carrier frequency} & {28~GHz} \\
BS transmit power & \makecell[l]{Rosslyn: 10~dBm \\ DeepMIMO O1\_28B: 20~dBm} \\
Noise power & $-81$~dBm \\
Number of generated channels & \makecell[l]{Rosslyn: 58,725 \\ DeepMIMO O1\_28B: 488,278} \\
Train / Validation / Test split & 0.6 : 0.2 : 0.2 \\
\bottomrule
\end{tabular}
\end{table}

\section{Performance Analysis}
\label{Sec.performance_analysis}

{
We evaluate our proposed beam alignment framework by comparing it with the following baselines:
\begin{itemize}
\item Learned probing beam approach with explicit CSI~\cite{ethan}
\item Exhaustive search over $\mF$ narrow beams, with and without noise
\item Two-tier hierarchical search, where the wide beams are generated using the alternating-minimization method with a closed-form expression (AMCF) algorithm~\cite{amcf}
\item Fixed DFT probing beams with a learned classifier~\cite{yan2020mmrapid,domae2021machine,cousik2021fast}
\item Site-specific probing beams obtained by pruning fixed DFT probing beams with a learned classifier~\cite{khan2025digital}
\item No-augmentation variant, where the random-phase encoder $\Phi(\vp_i(\mF))$ is replaced by the deterministic amplitude-only surrogate $\vp_i(\mF)^{\circ 1/2}$
\end{itemize}
\textcolor{black}{
The fixed DFT and DFT-pruning baselines are special cases of $\mW=\mF\mL$, where $\mL$ selects columns of $\mF$ instead of learning their linear combinations.}
For the pruned probing beams, we first train the model with $N_\mW=20$ beams and then iteratively remove the least effective probing beam to obtain the desired codebook size.

Except for exhaustive search and the 2-tier hierarchical search, we apply narrow-beam refinement: the BS sweeps the top-$k$ candidates output by $f(\cdot)$ and selects the beam that maximizes the measured SNR. 
When $k=1$, this reduces to directly using the top prediction from the probing measurements. 
With $U$ UEs, the beam-sweeping overhead of top-$k$ refinement is approximately $N_\mW + kU$ beam measurements (probing plus per-UE refinement). 
In comparison, exhaustive search requires $N_\mF$ narrow-beam measurements per UE, while the 2-tier hierarchical search requires approximately $N_\mW + \lceil N_\mF / N_\mW\rceil$ measurements per UE (one wide-beam sweep followed by a narrow-beam sweep within the selected sector), depending on the sectorization.
For detailed complexity analysis, see Section~\ref{Sec.complexity}.}
The channel dataset was partitioned into {$60\%$, $20\%$, and $20\%$ splits for training, validation, and test datasets, respectively.} 
We use a 64-beam DFT codebook for the narrow beam codebook $\mF$.

\subsection{Learned Probing Beam Patterns}

\begin{figure}[!t]
	\begin{center}	
		\subfigure[Rosslyn,\cite{ethan}]
		{\includegraphics[width=0.4\columnwidth,keepaspectratio]{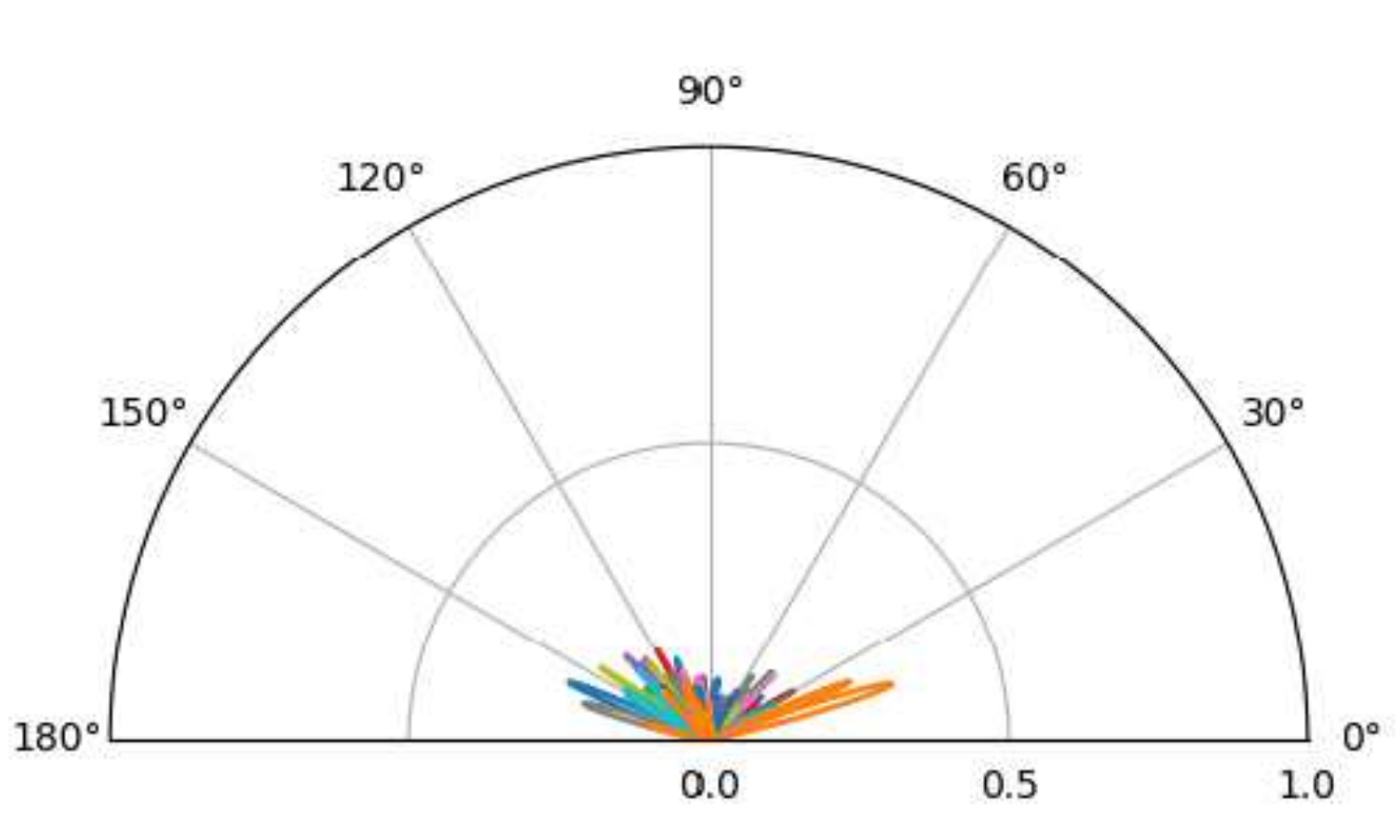}
			\label{pattern_ethan_Rosslyn}}
		\subfigure[Rosslyn, proposed]
		{\includegraphics[width=0.4\columnwidth,keepaspectratio]{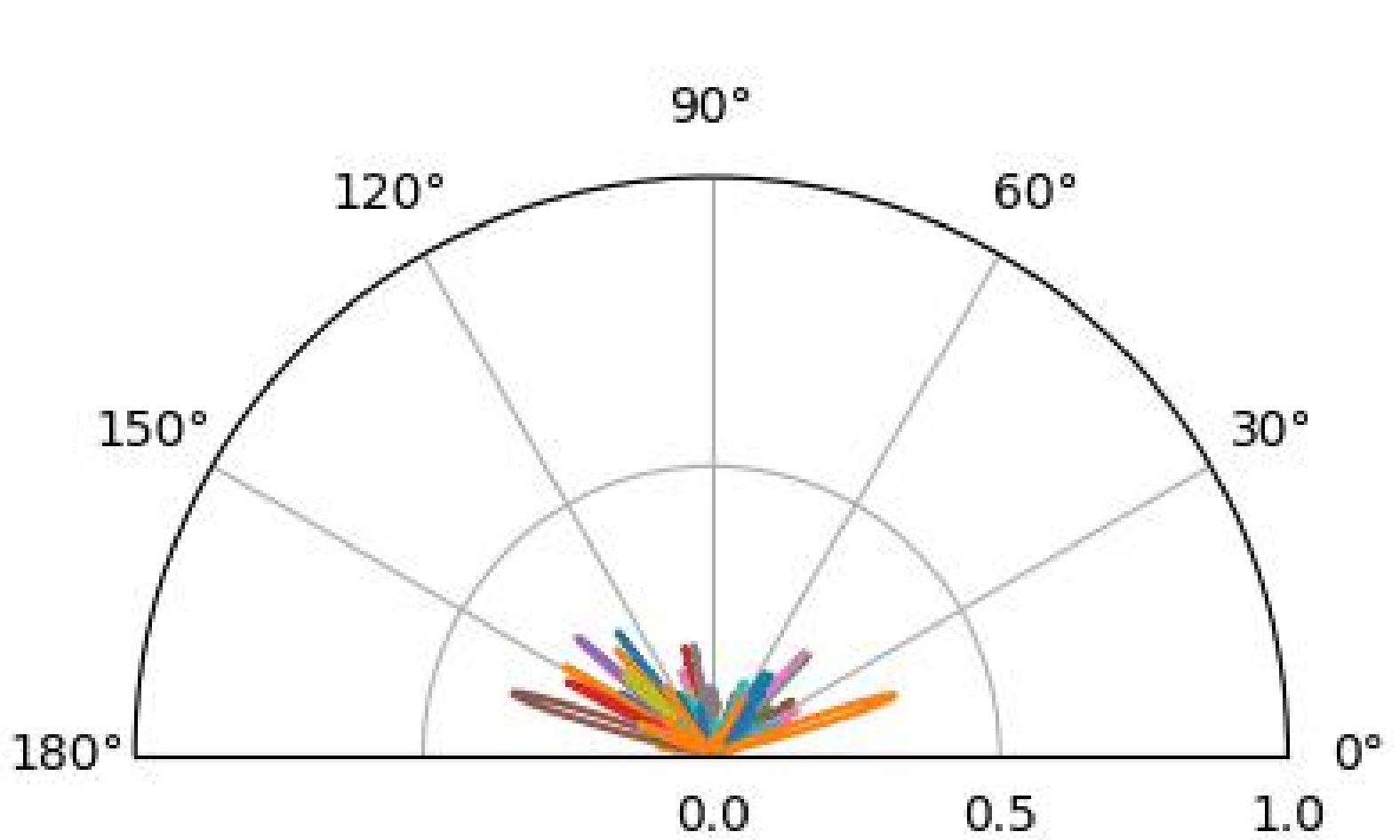}
			\label{pattern_proposed_Rosslyn}}
		\subfigure[DeepMIMO $\obdata$, \cite{ethan}]
		{\includegraphics[width=0.4\columnwidth,keepaspectratio]{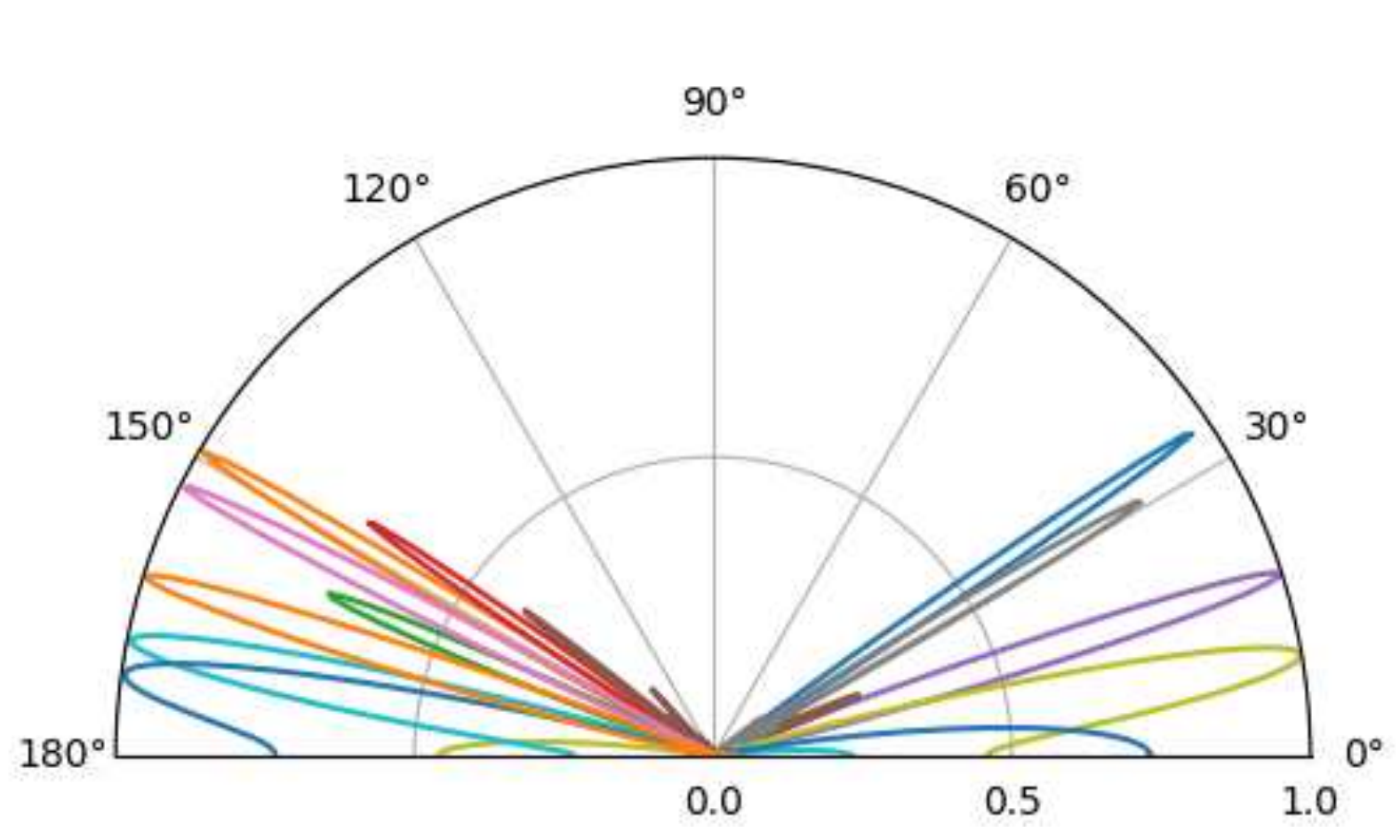}
			\label{pattern_ethan_O1_28B}}
		\subfigure[DeepMIMO $\obdata$, proposed]
		{\includegraphics[width=0.4\columnwidth,keepaspectratio]{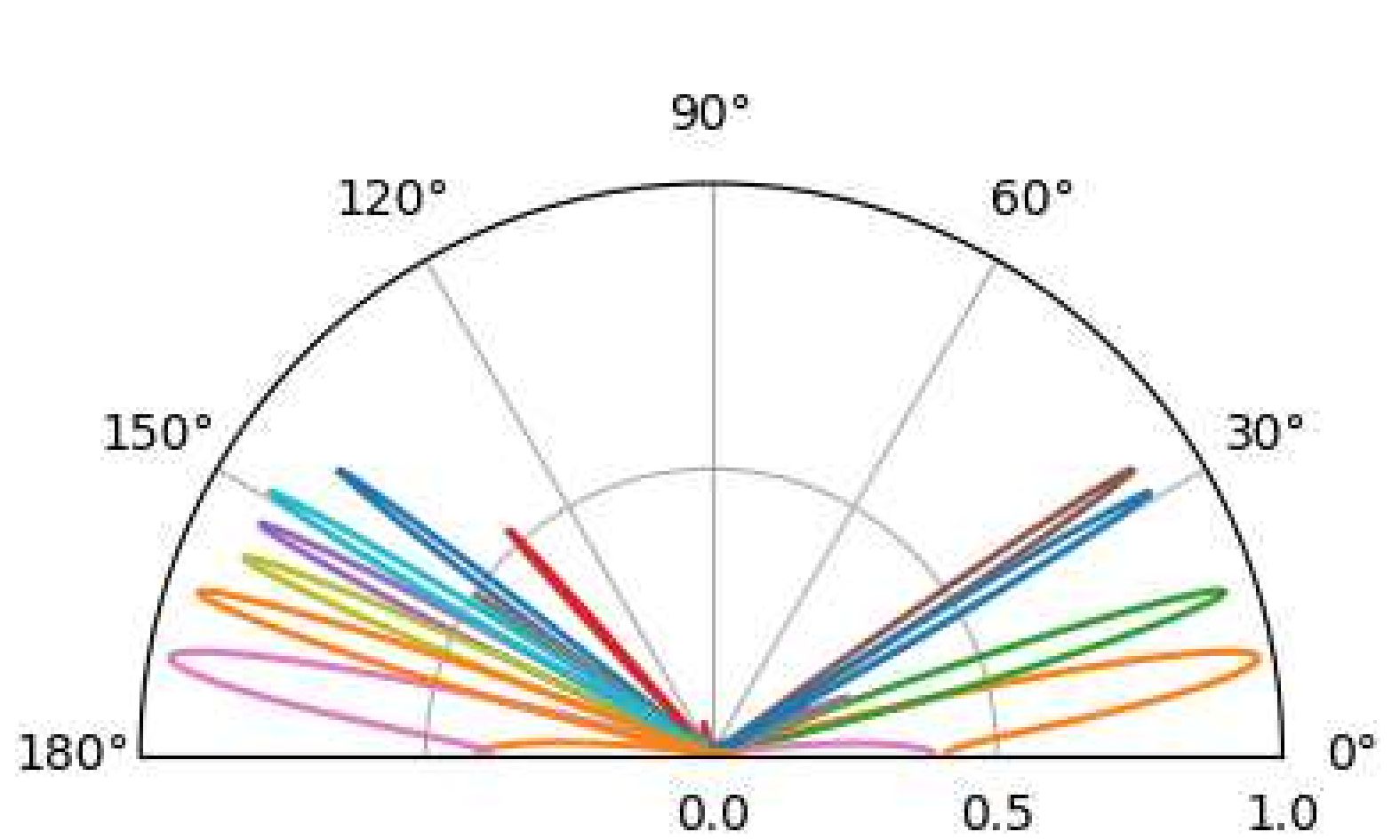}
		\label{pattern_proposed_O1_28B}}
	\caption{Learned probing beam patterns ($N_\mW=12$)}
\end{center}
\end{figure}

\begin{figure*}[t]
	\begin{center}	
		\subfigure[Rosslyn]	
		{\includegraphics[width=0.9\columnwidth,keepaspectratio]%
			{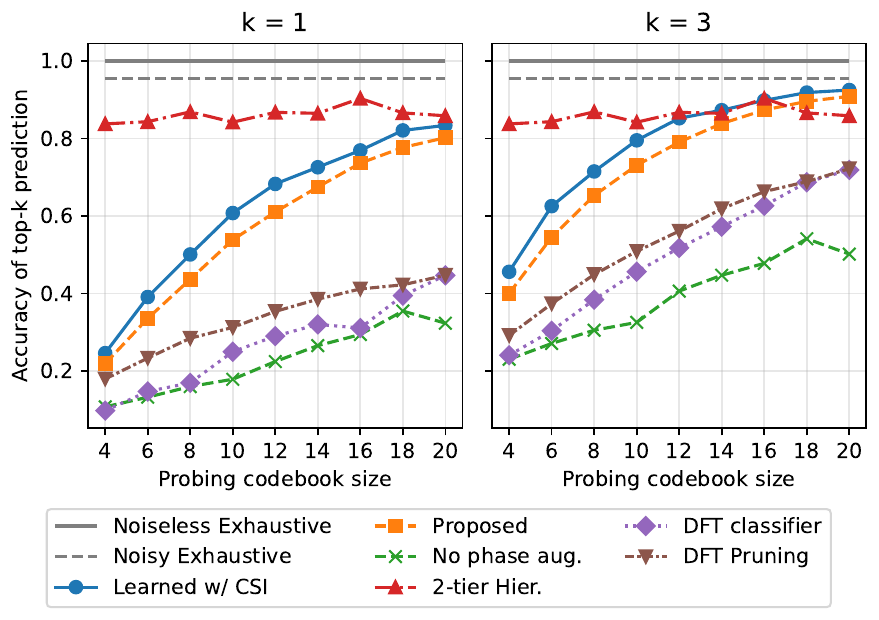}
			\label{accvsprobsize_rosslyn}}
		\subfigure[ DeepMIMO $\obdata$ ]
		{\includegraphics[width=0.9\columnwidth,keepaspectratio]%
			{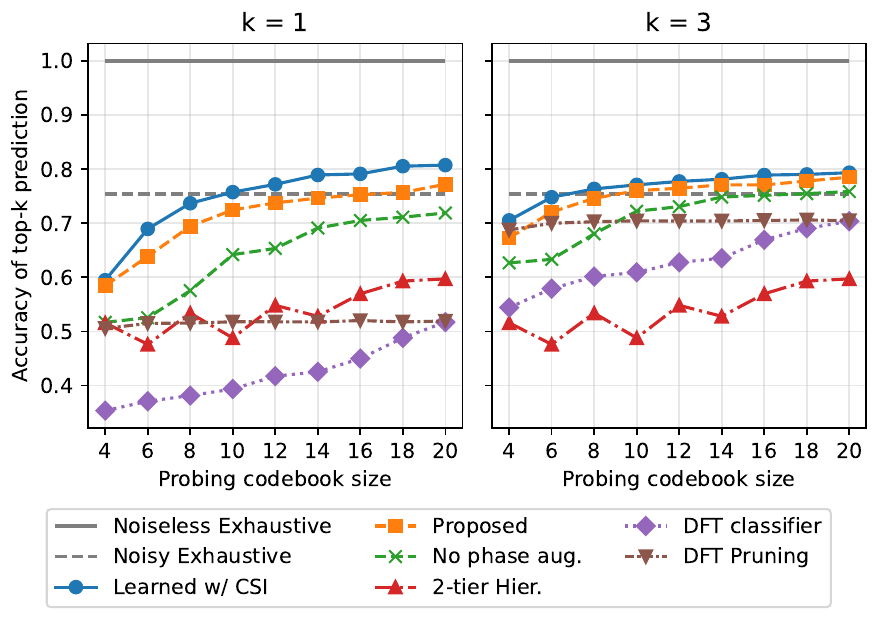}
			\label{accvsprobsize_o128b}}
		\subfigure[Rosslyn]
		{\includegraphics[width=0.9\columnwidth,keepaspectratio]%
			{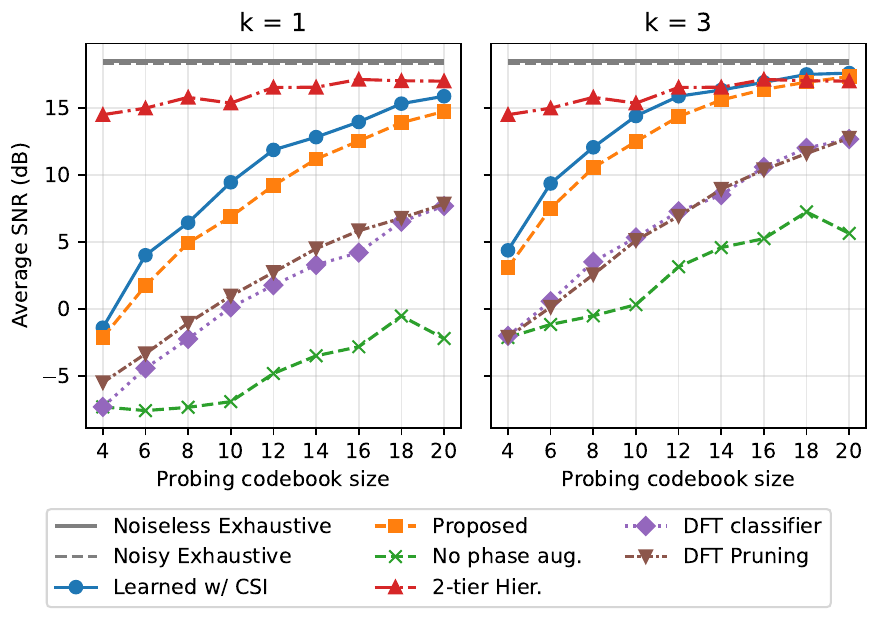}
			\label{snrvsprobsize_rosslyn}}
		\subfigure[ DeepMIMO $\obdata$ ]
		{\includegraphics[width=0.9\columnwidth,keepaspectratio]%
			{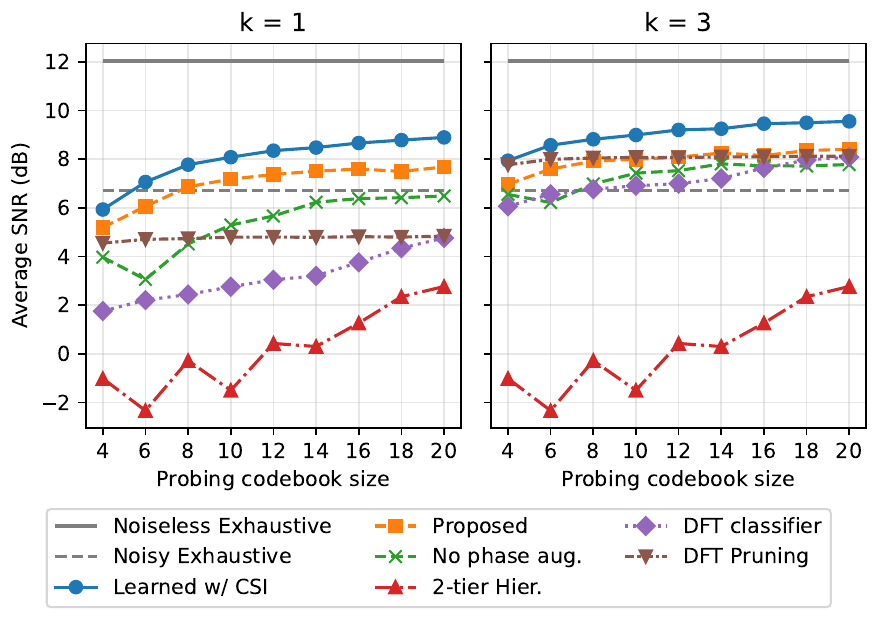}
			\label{snrvsprobsize_o128b}}
		\caption{The probing codebook size versus (a), (b) top-$k$ optimal beam prediction accuracy for the Rosslyn and DeepMIMO $\obdata$ dataset, and (c), (d) average DL SNR for top-$k$ predicted beams across the UEs for the Rosslyn and DeepMIMO $\obdata$ dataset. The top-$k$ prediction selects the $k$ most probable optimal narrow beam candidates as determined by the model and chooses the best beam among them through sweeping.}
	\end{center}
\end{figure*}

\begin{figure*}[t]
	\begin{center}	
		\subfigure[]	{\includegraphics[width=0.9\columnwidth,keepaspectratio]%
			{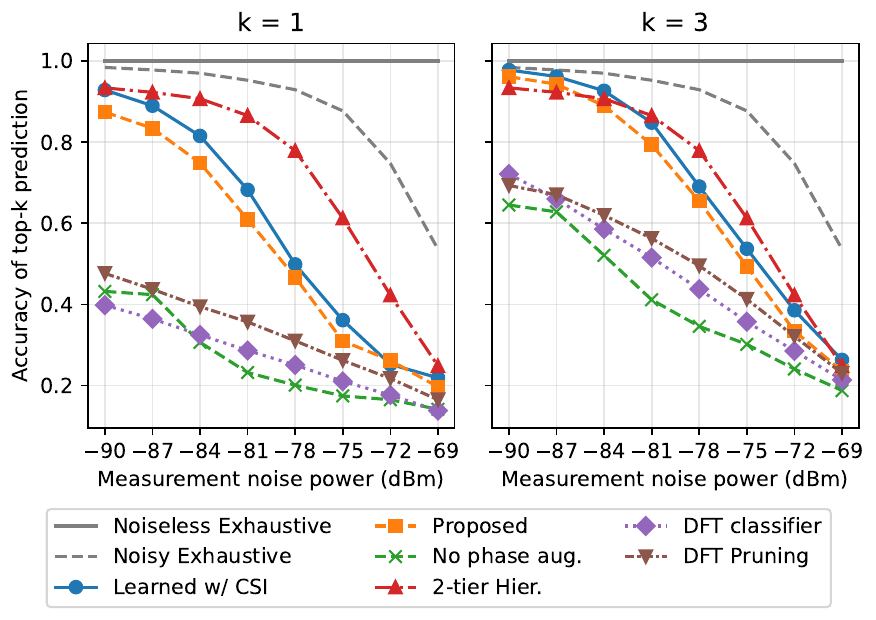}
			\label{noisevsacc_rosslyn}}
		\subfigure[]
		{\includegraphics[width=0.9\columnwidth,keepaspectratio]%
			{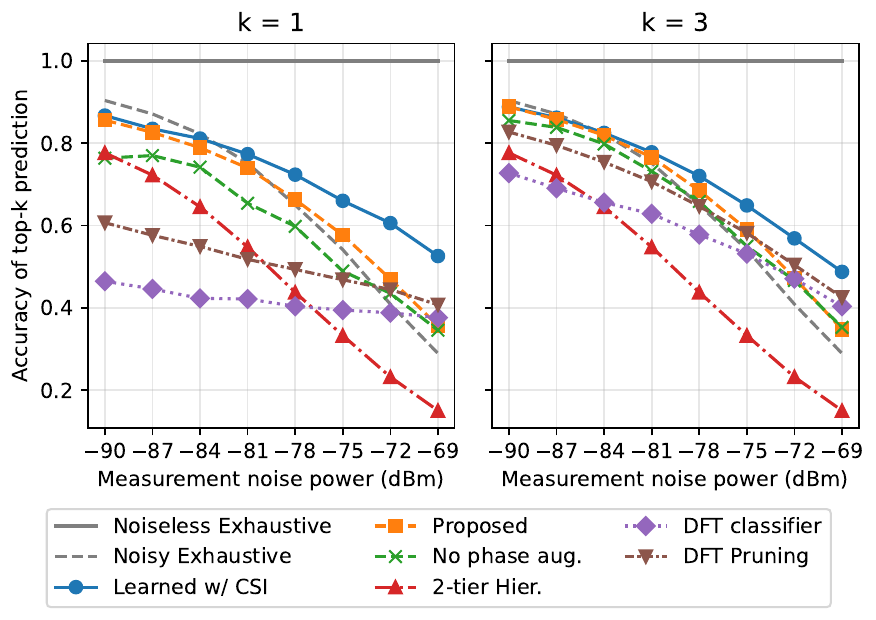}
			\label{noisevsacc_o128b}}
		\subfigure[Rosslyn]
		{\includegraphics[width=0.9\columnwidth,keepaspectratio]%
			{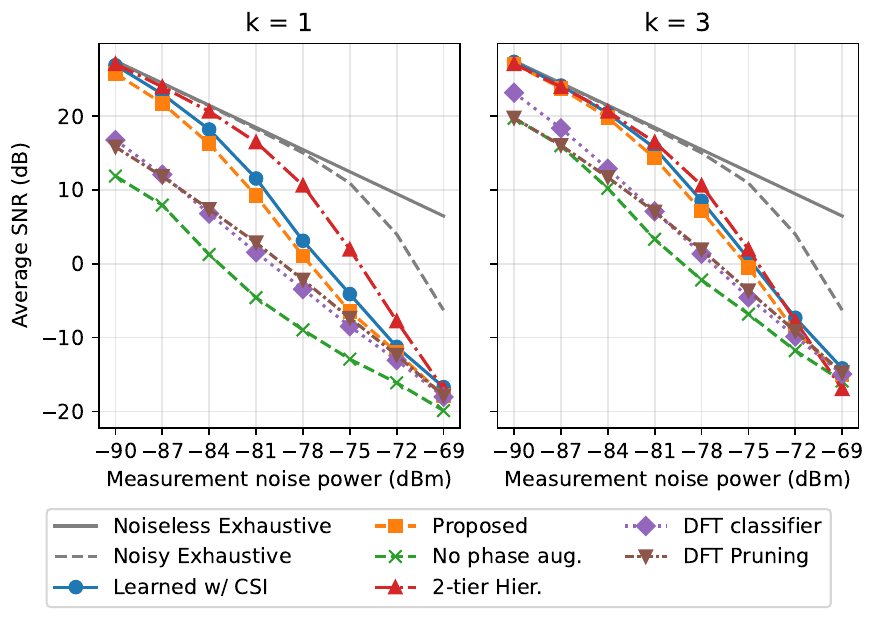}
			\label{noisevssnr_rosslyn}}
		\subfigure[ DeepMIMO $\obdata$ ]
		{\includegraphics[width=0.9\columnwidth,keepaspectratio]%
			{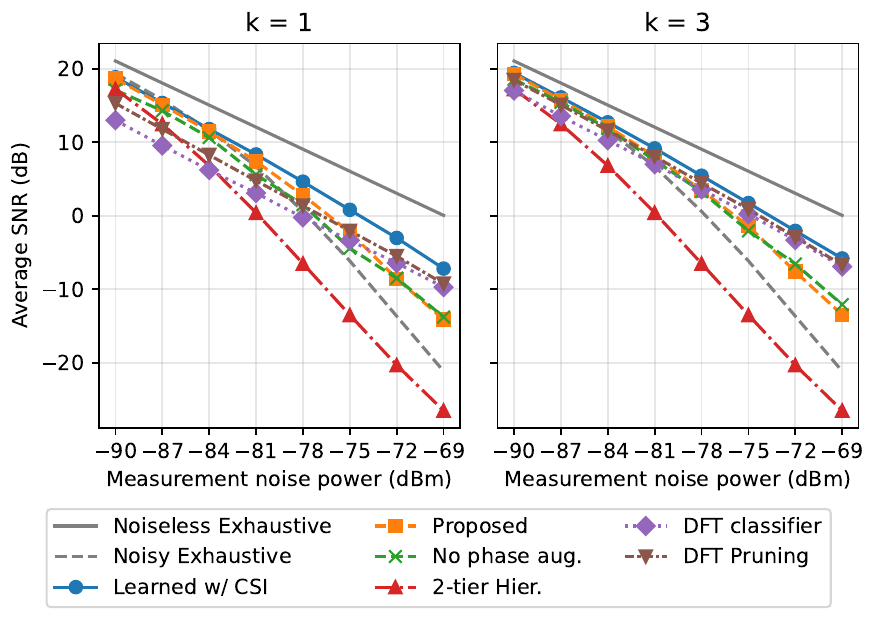}
			\label{noisevssnr_o128b}}
		\caption{Measurement noise power versus (a), (b) top-$k$ optimal narrow-beam prediction accuracy for the Rosslyn and DeepMIMO $\obdata$ datasets, and (c), (d) the average DL SNR achieved after selecting from the top-$k$ predicted narrow beams across UEs for each dataset.}
	\end{center}
\end{figure*}

\begin{figure*}[t]
	\begin{center}
		\subfigure[Rosslyn]
		{\includegraphics[width=0.8\columnwidth,keepaspectratio]%
			{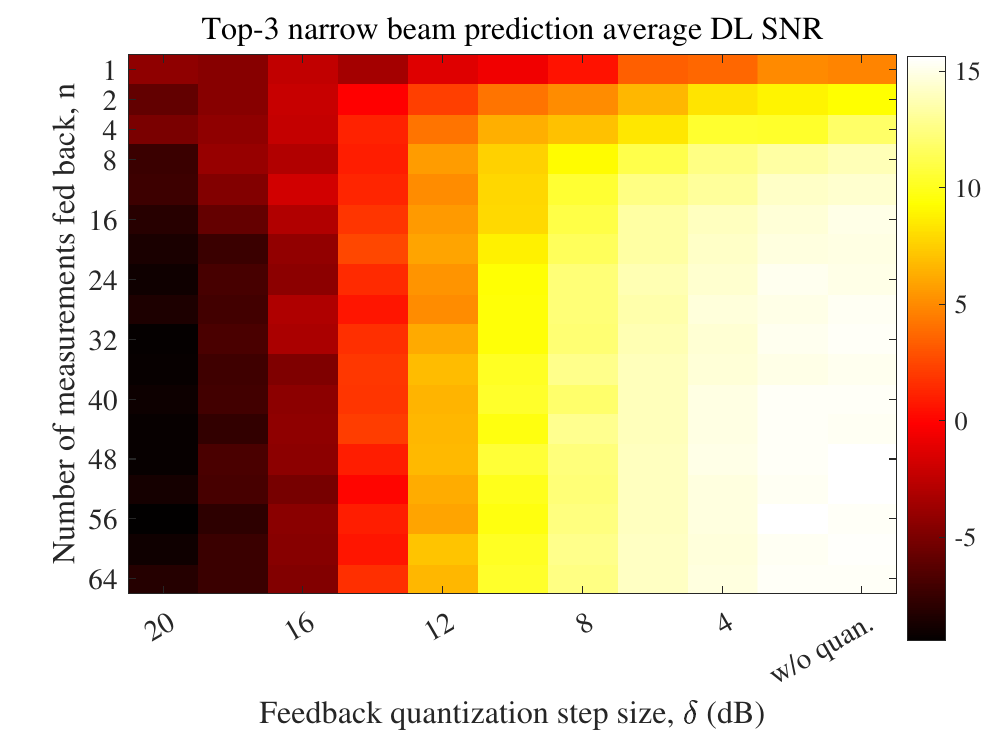}
			\label{heatmap_rosslyn}}
		\hspace{0.05\columnwidth} % Adjust the horizontal space as needed
		\subfigure[DeepMIMO $\obdata$]
		{\includegraphics[width=0.8\columnwidth,keepaspectratio]%
			{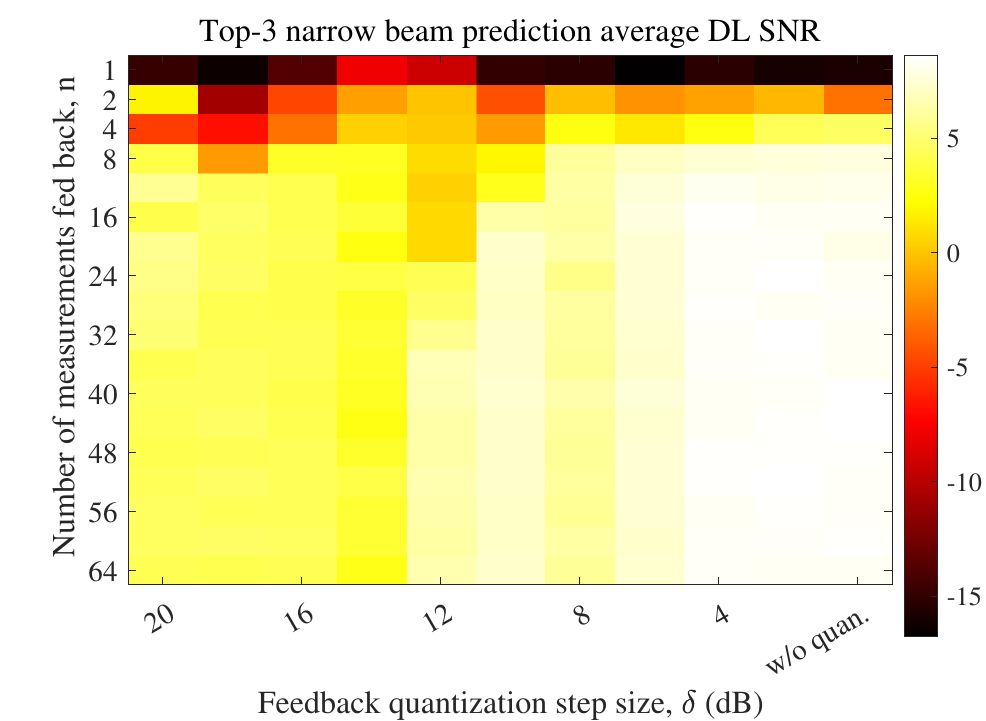}
			\label{heatmap_o128b}}
		\hspace{0.5\columnwidth} % Adjust the vertical space as needed
		\subfigure[Rosslyn]  
		{\includegraphics[width=0.87\columnwidth,keepaspectratio]%
			{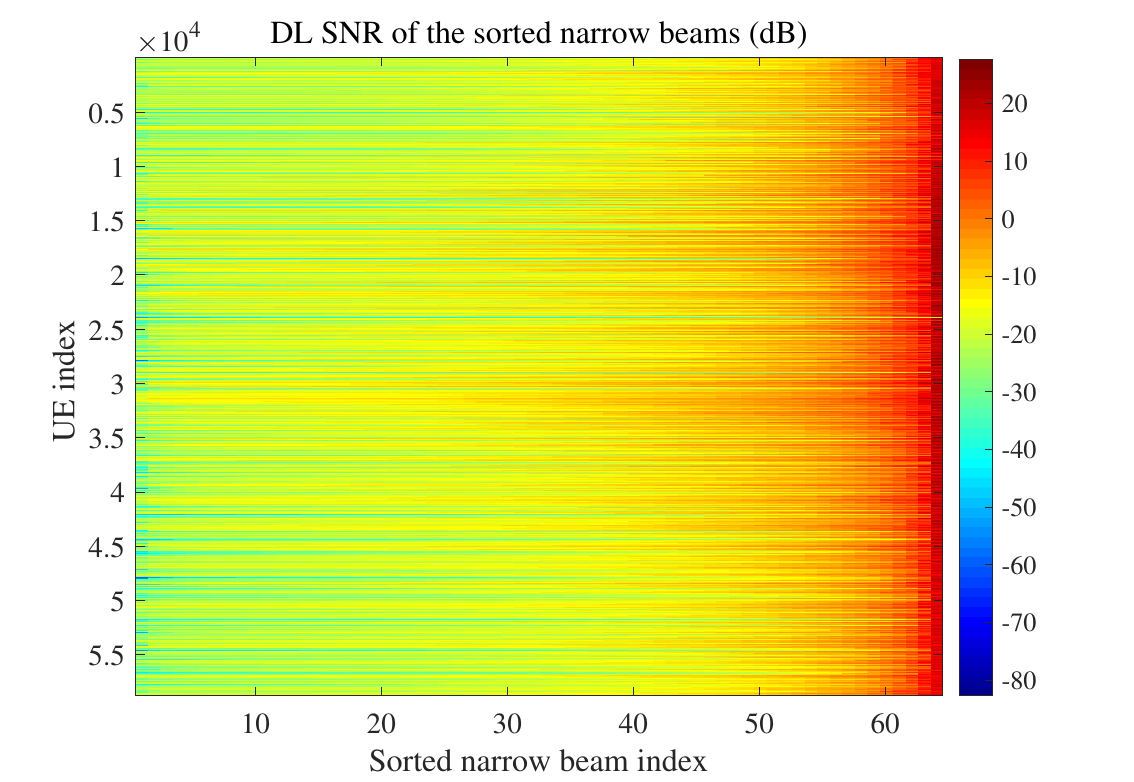}
			\label{sortedsnr_rosslyn}}
		\subfigure[DeepMIMO $\obdata$]
		{\includegraphics[width=0.87\columnwidth,keepaspectratio]%
			{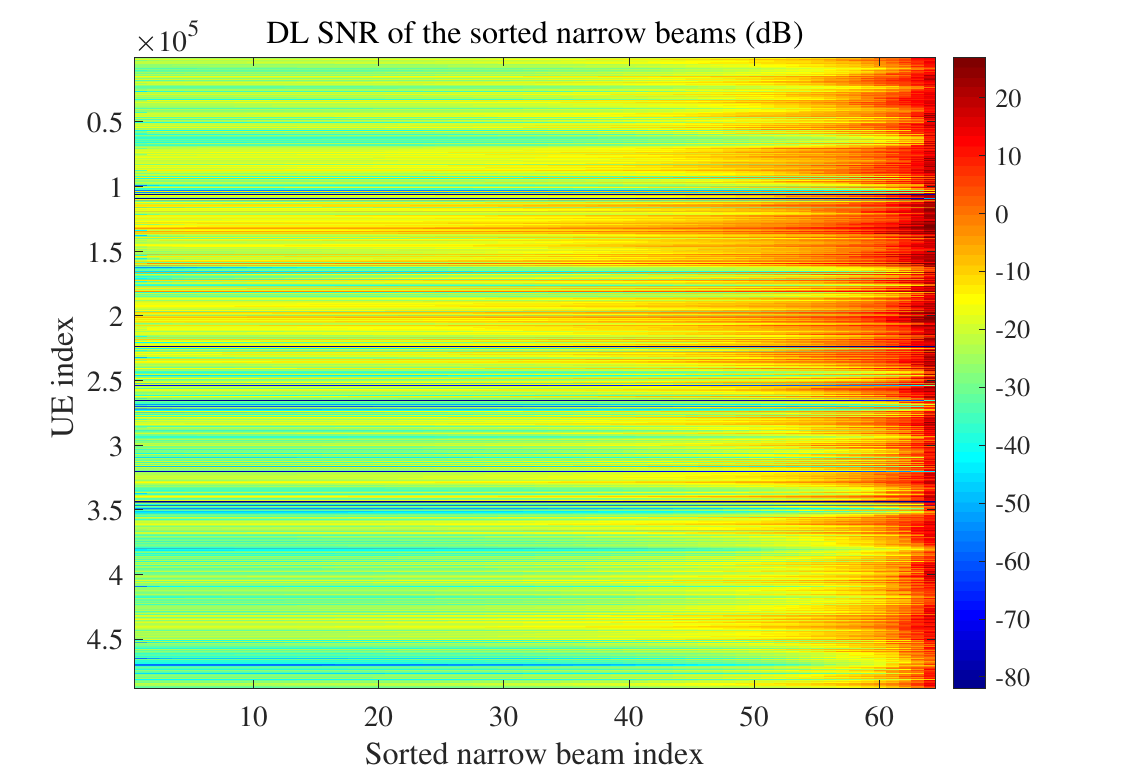}
			\label{sortedsnr_o128b}}
		
\caption{{Impact of limited UE feedback during training data collection. 
(a, b) Average DL SNR at deployment when the model is trained with top-$n$ narrow-beam feedback and RSRP quantization with step size of $\delta$ dB (fixed $N_\mW=12$, $k=3$). 
(c, d) Sorted narrow-beam DL SNRs across UEs, illustrating that only a few narrow beams provide significant power for most UEs.}}
	\end{center}
\end{figure*}

Fig.~\ref{pattern_proposed_Rosslyn} and Fig.~\ref{pattern_proposed_O1_28B} depict the proposed probing beam pattern with probing codebook size $N_\mW=12$, in the Rosslyn and the DeepMIMO $\obdata$ environments, respectively. Fig.~\ref{pattern_ethan_Rosslyn} and Fig.~\ref{pattern_ethan_O1_28B} depict the probing beams proposed in the prior work, with $N_\mW=12$. 
{The maximum beam gain of the narrow DFT codebook is normalized to 1.0.}
It is observed that our proposed method learns similar but different probing beams compared to those of the prior work. In the Rosslyn environment where most of the UEs are in LOS, it learns fairly uniform probing beams. In the DeepMIMO $\obdata$ environment where the UEs are mainly in NLOS, it learns probing beams that focus energy onto the UE grid, detouring around the obstacles. Note that the beams in Fig.~\ref{pattern_proposed_O1_28B} and Fig.~\ref{pattern_ethan_O1_28B} learn the reflector's location. 
The learned probing beams feature multiple main lobes oriented towards directions that can effectively target regions where UEs are located. From this perspective, it is intuitive that the proposed beam alignment method offers greater advantages in NLOS environments than in LOS environments, as we will discuss in the following section.

{
\subsection{Influence of Probing Codebook Size}
Fig.~\ref{accvsprobsize_rosslyn} and~\ref{accvsprobsize_o128b} report the narrow-beam prediction accuracy for different probing codebook sizes $N_\mW$ in the Rosslyn and DeepMIMO $\obdata$ environments, respectively. 
Fig.~\ref{snrvsprobsize_rosslyn} and~\ref{snrvsprobsize_o128b} show the corresponding average DL SNR after beam selection across UEs, using top-$k$ refinement. 
Here, accuracy indicates whether the selector $f(\cdot)$ predicts the noiseless optimal narrow beam $j_i^\star$ (i.e., the beam maximizing the narrow-beam gain in the absence of measurement noise). 
Note that with a large narrow-beam codebook, adjacent beams may yield similar gains; thus, selecting a slightly misaligned beam can cause only a minor SNR loss while still being counted as an error. 
For this reason, accuracy is provided mainly for reference, whereas the achieved SNR is the more practically relevant metric.

Overall, the proposed method outperforms fixed-DFT probing with learned classifiers~\cite{yan2020mmrapid,domae2021machine,cousik2021fast} and pruning-based probing-beam baselines~\cite{khan2025digital} in both accuracy and achieved SNR, with particularly clear gains when no additional refinement is performed ($k=1$). 
This improvement stems from learning site-specific probing beams instead of relying on a fixed DFT codebook. 
The trend is more pronounced in the DeepMIMO $\obdata$ dataset, where only a few dominant paths exist; consequently, effective probing-beam learning yields larger benefits (see Fig.~\ref{o128b}). 
Consistent with this intuition, DFT pruning performs relatively well at small $N_\mW$ in DeepMIMO $\obdata$, illustrating that removing ineffective DFT beams can partially adapt to the site-specific propagation characteristics.

Compared to the learned probing approach with explicit CSI~\cite{ethan}, our method is consistently outperformed across both datasets and metrics, since~\cite{ethan} leverages explicit CSI whereas our method relies on implicit information through noisy probing measurements. 
We also note that~\cite{ethan} is trained with the noiseless label $j_i^\star$, while our model is trained using the noisy best-beam label $\hat{j}_i^\star$. 
Because the accuracy metric here is computed against $j_i^\star$,~\cite{ethan} benefits from access to ground-truth supervision. 
Nevertheless, the resulting SNR gap remains modest (e.g., about 2~dB and 1~dB in Rosslyn and DeepMIMO $\obdata$, respectively).

Relative to exhaustive search, in the Rosslyn environment the proposed method approaches the exhaustive-search performance with $N_\mW=20$ probing beams when $k=3$. 
In DeepMIMO $\obdata$, the gains are larger: the proposed method is on par with exhaustive search using only 8 probing beams ($k=3$) or 14 probing beams ($k=1$). 
\textcolor{black}{For clarity, noisy exhaustive search refers to exhaustive beam sweeping over noisy received-power measurements, whereas noiseless exhaustive search selects the beam with the maximum true narrow-beam SNR and serves as an upper-bound reference.}
Interestingly, in DeepMIMO $\obdata$ (NLOS), the proposed method can even exceed the noisy exhaustive search in terms of achieved SNR for sufficiently large probing codebooks (e.g., $N_\mW\ge 16$ for $k=1$ or $N_\mW\ge 10$ for $k=3$). 
This occurs because measurement noise can degrade naive power-based best-beam selection in exhaustive search, whereas the learned selector is more robust to noise and the learned probing beams can provide higher effective probing gains. 
For reference, we also report the noiseless exhaustive-search results. 
In Rosslyn, most UEs have relatively high SNR, so the difference between noisy and noiseless exhaustive search is negligible. 
In contrast, DeepMIMO $\obdata$ exhibits fewer effective paths and larger inter-UE variability in the best-beam SNR (see Fig.~\ref{sortedsnr_rosslyn} and~\ref{sortedsnr_o128b}); if the fixed DFT beams do not closely align with the dominant paths, the received power differences across beams shrink and noise can dominate the selection.

Compared to the AMCF-based 2-tier hierarchical search, which incurs substantially higher per-UE sweeping overhead, the proposed method achieves higher SNR with $N_\mW=18$ probing beams ($k=3$) in Rosslyn and consistently outperforms the 2-tier hierarchical search across all probing codebook sizes in DeepMIMO $\obdata$.

\color{black}{
We also evaluate a no-augmentation variant that replaces $\Phi(\vp_i(\mF))$ with the narrow beam amplitude $\vp_i(\mF)^{\circ 1/2}$, while keeping the same learnable $\mL$ and classifier. 
This variant consistently underperforms the proposed method.
The performance loss is more pronounced in Rosslyn, where many narrow beams have non-negligible powers and the unknown relative phases strongly affect the combining induced by $\mL$. 
In DeepMIMO $\obdata$, fewer dominant beams make this phase mismatch less severe, but the proposed random-phase encoder still provides consistently better performance.
This confirms that setting the missing phases to zero creates a training-deployment mismatch, since $|\vp_i(\mF)^{\circ 1/2}\mL|^{\circ 2}$ does not generally correspond to the actual probing power $\vp_i(\mW)$.
}
\color{black}

\subsection{Robustness to Noise}
Figs.~\ref{noisevsacc_rosslyn} and~\ref{noisevsacc_o128b} report the narrow-beam prediction accuracy as the measurement noise power increases, while Figs.~\ref{noisevssnr_rosslyn} and~\ref{noisevssnr_o128b} show the corresponding average downlink (DL) SNR across UEs. In all cases, the probing codebook size is fixed to $N_\mW=12$.

Across both datasets and for both metrics, the proposed method and the CSI-aided baseline~\cite{ethan} consistently outperform the fixed-DFT baselines. Similar to the previous section,~\cite{ethan} maintains a relatively constant advantage over the proposed method across the entire noise range, which is expected because~\cite{ethan} leverages explicit CSI whereas our method relies on implicit information through noisy probing measurements.

As the noise power increases (i.e., the measurement SNR decreases), the gap between learned probing-beam methods and fixed-DFT baselines narrows. In particular, DFT pruning approaches the proposed method at high-noise regimes. This trend is consistent with the fact that learning site-specific probing beams becomes less reliable when the training labels themselves are noisy and the effective DL SNR is extremely low (roughly in the DL SNR range of $-10$ to $5$~dB in Fig.~\ref{noisevssnr_o128b} with the optimal narrow beam); in such regimes, measurement noise can dominate the beam-gain differences and degrade the quality of the learned probing beam.

Compared to exhaustive search, the proposed method again matches or exceeds the noisy exhaustive-search performance in the DeepMIMO $\obdata$ dataset. This occurs because measurement noise can corrupt naive power-based best-beam selection in exhaustive search, whereas the learned selector (together with learned probing beams) can be more robust to noisy measurements.

The 2-tier hierarchical search performs relatively well in the Rosslyn (LOS) environment: for $k=1$, it outperforms the other learned baselines (except exhaustive search) but at the cost of substantially higher per-UE sweeping overhead. With modest refinement ($k=3$), the proposed method becomes comparable to the 2-tier hierarchical search in Rosslyn. In the DeepMIMO $\obdata$ dataset, the proposed method with $k=1$ already outperforms the 2-tier hierarchical search across the full noise range.

\textcolor{black}{
The no-augmentation variant shows a similar trend under varying noise levels, remaining consistently below the proposed method. 
This indicates that the deterministic amplitude-only surrogate is not sufficient to emulate deployment-time probing measurements, since it imposes a zero-phase convention on the narrow-beam responses.}

Overall, these results indicate that our approach remains competitive with prior work in both beam-alignment effectiveness and training overhead, while being more practical for deployment since it does not require explicit CSI. 
}

\begin{table*}[t]
\caption{Overhead comparison ($U$ UEs per alignment).}
\label{tab:complexity}
\centering
\setlength{\tabcolsep}{3.2pt}
\renewcommand{\arraystretch}{1.12}
\footnotesize
\begin{tabular}{lc|cc|cccc}
\toprule
\multirow{2}{*}{Method} &
\multirow{2}{*}{\makecell{Learned\\Probing}} &
\multicolumn{2}{c|}{\textbf{Training data}} &
\multicolumn{4}{c}{\textbf{Deployment}} \\
\cmidrule(lr){3-4}\cmidrule(lr){5-8}
& &
Beam TX &
UE feedback (per-UE) &
Beam TX &
UE feedback (per-UE) &
UE compute &
BS compute \\
\midrule
Exhaustive &
\texttimes &
$N_\mF$ &
$N_\mF$ RSRP &
$N_\mF$ &
1 index &
-- &
-- \\

Hier.~\cite{amcf} &
\texttimes &
-- &
-- &
$\approx K + ({N_\mF}/K)U$ &
2 indices &
-- &
-- \\

ML (fixed)~\cite{yan2020mmrapid,domae2021machine,cousik2021fast} &
\texttimes &
$K{+}N_\mF$ &
$K$ RSRP + 1 index &
$K \, (+\,kU)$ &
$K$ RSRP (${+}\,1$ index) &
-- &
NN \\

CS/NNLS~\cite{song2018scalable,khordad2023compressive} &
\texttimes &
-- &
-- &
$K$ &
1 index &
NNLS &
-- \\

CSI-joint~\cite{ethan} &
\checkmark &
-- &
full CSI &
$K \, (+\,kU)$ &
$K$ RSRP (${+}\,1$ index) &
-- &
NN \\

\textbf{Proposed} &
\checkmark &
$N_\mF$ &
$N_\mF$ RSRP &
$K \, (+\,kU)$ &
$K$ RSRP (${+}\,1$ index) &
-- &
NN \\

\textbf{Proposed (reduced)} &
\checkmark &
$N_\mF$ &
$n$ RSRP (quantized,\ $\delta$ dB) &
$K \, (+\,kU)$ &
$K$ RSRP (${+}\,1$ index) &
-- &
NN \\
\bottomrule
\end{tabular}
\end{table*}

{
\subsection{Reducing UE Feedback Overhead in Training Data Collection}
\label{Sec.Reduced}

So far, we have focused on reducing the beam alignment feedback overhead in the deployment phase. 
However, for a site-specific framework, the overhead of \emph{training data collection} is also important, particularly when the probing codebook and beam selector must be periodically updated as the environment evolves. 
A key advantage of measurement-driven approaches over ray-tracing is that training data can be collected automatically from operational networks using standard beam management measurements, enabling periodic model refresh as the environment evolves.
In practice, such refresh requires occasional data-collection rounds, during which narrow-beam measurements are gathered to update the dataset.

In our baseline formulation, during the training data collection phase, each UE reports the exact received power for \emph{every} narrow beam \emph{without} quantization, which can impose a large uplink feedback burden. 
In this subsection, we study how reduced and quantized UE feedback during training data collection affects the performance of the proposed beam alignment framework. 
Specifically, we consider two feedback parameters: (i) the number of reported narrow-beam measurements per UE ($n$) and (ii) the RSRP quantization step size ($\delta$~dB). 
Each UE reports only the indices and (quantized) powers of its top-$n$ strongest narrow beams, while the BS sets the unreported beam powers to zero when forming the training samples. 
Following 3GPP beam management studies~\cite{rsrp1,rsrp2}, the reported powers are uniformly quantized in the log (dB) domain. 
During deployment, the signaling procedure is unchanged; the UE reports quantized powers for all learned probing beams.

Fig.~\ref{heatmap_rosslyn} and Fig.~\ref{heatmap_o128b} show the average DL SNR ($k=3$, $N_\mW=16$) achieved at deployment when the model is trained using reduced and quantized narrow-beam feedback, parameterized by $(n,\delta)$. 
The bottom-right corner corresponds to the ideal training feedback case, where each UE reports unquantized powers for all narrow beams ($n=N_\mF$, $\delta=0$) yielding 8.29~dB (Rosslyn) and 15.42~dB (DeepMIMO $\obdata$), matching the corresponding case in Fig.~\ref{snrvsprobsize_rosslyn} and Fig.~\ref{snrvsprobsize_o128b}.
Even under aggressive feedback reduction during training (e.g., top-$n=8$ out of 64 beams with $\delta=4$~dB quantization), the average DL SNR decreases only moderately to 7.51~dB and 12.58~dB, respectively. 
Overall, the results indicate that limited and coarsely quantized narrow-beam feedback can be sufficient for training, enabling substantial reduction of the uplink feedback required for dataset collection while preserving most of the deployment-phase SNR performance.

Fig.~\ref{sortedsnr_rosslyn} and Fig.~\ref{sortedsnr_o128b} further justify top-$n$ reporting by showing that, for each UE, only a few narrow beams provide meaningful SNR while the rest are near the noise floor.
We observe that, for most UE locations, only a small subset of narrow beams yields meaningful received power, whereas the remaining beams are near the noise floor. 
Thus, reporting all narrow beams can be wasteful and may even be counterproductive for training, since low-SNR measurements are more susceptible to noise. 
Consistent with this, the highest average DL SNR is achieved at ($n$=32, $\delta$=2~dB) in Rosslyn and at ($n$=52, without quantization) in DeepMIMO $\obdata$. 
Reporting only the effective beams is also beneficial for quantization: across all UEs, the dynamic range between the strongest and weakest beams is 88~dB (Rosslyn) and 90~dB (DeepMIMO $\obdata$), whereas restricting to the top-8 beams reduces it to 21~dB and 35~dB, respectively. 
This reduced range directly lowers the number of bits required to quantize the reported powers, further decreasing the feedback overhead during training data collection.
}

\subsection{Complexity Analysis}
\label{Sec.complexity}

{
Table~\ref{tab:complexity} summarizes the training/deployment overhead and the main online computation.

\subsubsection{Training and Deployment Overhead}
For site-specific training-data collection, the proposed framework uses a conventional narrow-beam sweep over $\mF$, requiring $N_\mF$ downlink reference transmissions per UE sample and $N_\mF$ RSRP values fed back per UE (Table~\ref{tab:complexity}). This cost is amortized since it is performed once per site (and intermittently for refresh). The proposed \emph{reduced} mode (Section~\ref{Sec.Reduced}) lowers the training feedback to $n$ RSRP values per UE by reporting only top-$n$ beams with quantization. Compared to the fixed-probing ML approaches~\cite{yan2020mmrapid,domae2021machine,cousik2021fast}, the proposed method does not require collecting probing-beam measurements during training, thus saving an additional $K$ beam transmissions.

At deployment, exhaustive search requires $N_\mF$ beam transmissions and an index feedback per UE. Direct-inference probing-based methods, including ours, significantly save the number of beam sweeps to $K(=N_\mW)\ll N_\mF$ and collect $K$ RSRP values per UE, with an optional top-$k$ refinement resulting in $K+kU$ beam transmissions and $K$ RSRP values plus a single index (among the $k$ candidates) per UE.

\subsubsection{Online Computation}
Our learned probing codebook satisfies $\mW=\mF\mL$ with $\mL\in\mathbb{C}^{N_\mF\times N_\mW}$, whereas CSI-joint probing learning commonly parameterizes $\mW\in\mathbb{C}^{N_a\times N_\mW}$ directly in the antenna domain~\cite{ethan}. These parameterizations scale as $\mathcal{O}(N_\mF N_\mW)$ and $\mathcal{O}(N_a N_\mW)$ complex parameters, respectively; for typical designs where $N_\mF$ is on the order of $N_a$, they are of comparable size. Importantly, at deployment, the probing beams are precomputed offline and stored at the BS; hence forming $\mW$ does not incur runtime compute.

The online inference at the BS is a feed-forward NN classifier mapping a $K(=N_\mW)$-dimensional probing-power vector to one of $N_\mF$ beams. For the two-hidden-layer multi-layer perceptron (MLP) used in this paper (Table~\ref{tab:nn}), the per-UE computational complexity scales as
\begin{align}
\mathcal{O}\!\left(N_\mW^2 + N_\mW N_\mF\right).
\end{align}
This scaling applies to essentially all ML-based probing-to-beam classifiers~\cite{yan2020mmrapid,domae2021machine,cousik2021fast,ethan}. Furthermore, classifier complexity can be adjusted by shrinking/expanding the network.
In contrast, CS/NNLS-based methods typically solve an NNLS problem online often at the UE to recover an angular-domain power profile. A typical per-iteration complexity is $\mathcal{O}(N_\mF^2)$, making NNLS substantially heavier than a small MLP classifier in practice.
}

\section{{\fontsize{11}{14}\selectfont Concluding Remarks}}
\label{Sec.conclusion}

\textcolor{black}{In this paper, we proposed a measurement-driven beam alignment framework that learns site-specific probing beams and a narrow-beam selector from narrow-beam power measurements, without requiring explicit CSI. 
The proposed method approaches the CSI-aided learned-probing baseline within about a 1--2~dB average DL SNR gap and, in the NLOS scenario, achieves near-exhaustive-search performance using only 8 learned probing beams with top-3 refinement instead of sweeping all 64 narrow beams. 
We also showed that reduced and quantized UE feedback can be sufficient for training, supporting practical dataset collection and model refresh. 
Future work includes extending the framework to multi-cell deployments, temporal beam prediction, and mobility-aware beam alignment.}

\appendices

\section*{Acknowledgment}
This work was supported by IITP grant funded by the Korea government (MSIT) (No. RS-2024-00428780) and Samsung Electronics.

\bibliographystyle{IEEEtran}
%\balance % BALANCING THE LAST PAGE


\bibliography{beambeam}

\begin{IEEEbiography}
[{\includegraphics[width=1in,height=1.25in,clip,keepaspectratio]{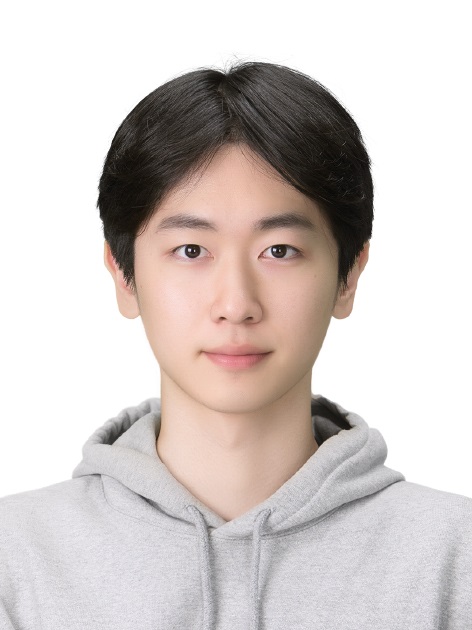}}]{Jongwoo Kwak} (Member, IEEE) received the B.S. degree from the School of Integrated Technology, Yonsei University, Korea, in 2017 and the Ph.D. degree from the same school in 2024. He is currently a Staff Engineer with Samsung Electronics, Suwon, South Korea. His research interests include 5G and beyond-5G wireless communications.
\end{IEEEbiography}

\begin{IEEEbiography}
[{\includegraphics[width=1in,height=1.25in,clip,keepaspectratio]{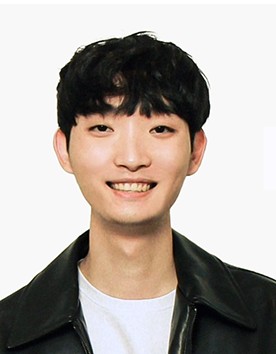}}]{Hanju Yoo} (Member, IEEE) received the B.S. degree (summa cum laude) and Ph.D. degree from the School of Integrated Technology, Yonsei University, South Korea, in 2021 and 2026, respectively. He is currently a Postdoctoral Researcher with the Computing Research Institute, Yonsei University. His research interests include semantic communications, wireless system prototyping, and wireless digital twins.
\end{IEEEbiography}

\begin{IEEEbiography}
[{\includegraphics[width=1in,height=1.25in,clip,keepaspectratio]{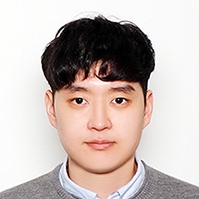}}]{Jaeyoung Choi} (Member, IEEE) received the B.S. and Ph.D. degrees in electrical and electronic engineering from Yonsei University, Seoul, South Korea, in 2013 and 2020, respectively. Since 2020, he has been with Samsung Electronics, where he has been involved in PHY and MAC layer design for the LTE/NR and B5G systems. His current research interests include MAC layer resource allocation techniques such as full-duplex systems, non-orthogonal multiple-access, edge computing systems, and computation resource sharing.
\end{IEEEbiography}

\begin{IEEEbiography}
[{\includegraphics[width=1in,height=1.25in,clip,keepaspectratio]{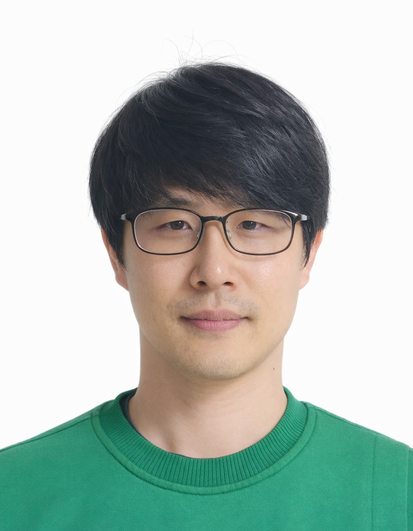}}]{Soomin Ko} (Member, IEEE) received the B.S. and Ph.D. degrees in Electrical Engineering and Computer Science from Seoul National University, Seoul, Korea, in 2006 and 2012, respectively. He is currently a Principal Engineer in the Network Business, Samsung Electronics. His current research interests include radio resource allocation, cooperative communications, and inter-cell interference mitigation.
\end{IEEEbiography}

\begin{IEEEbiography}[{\includegraphics[width=1in,height=1.25in,clip,keepaspectratio]{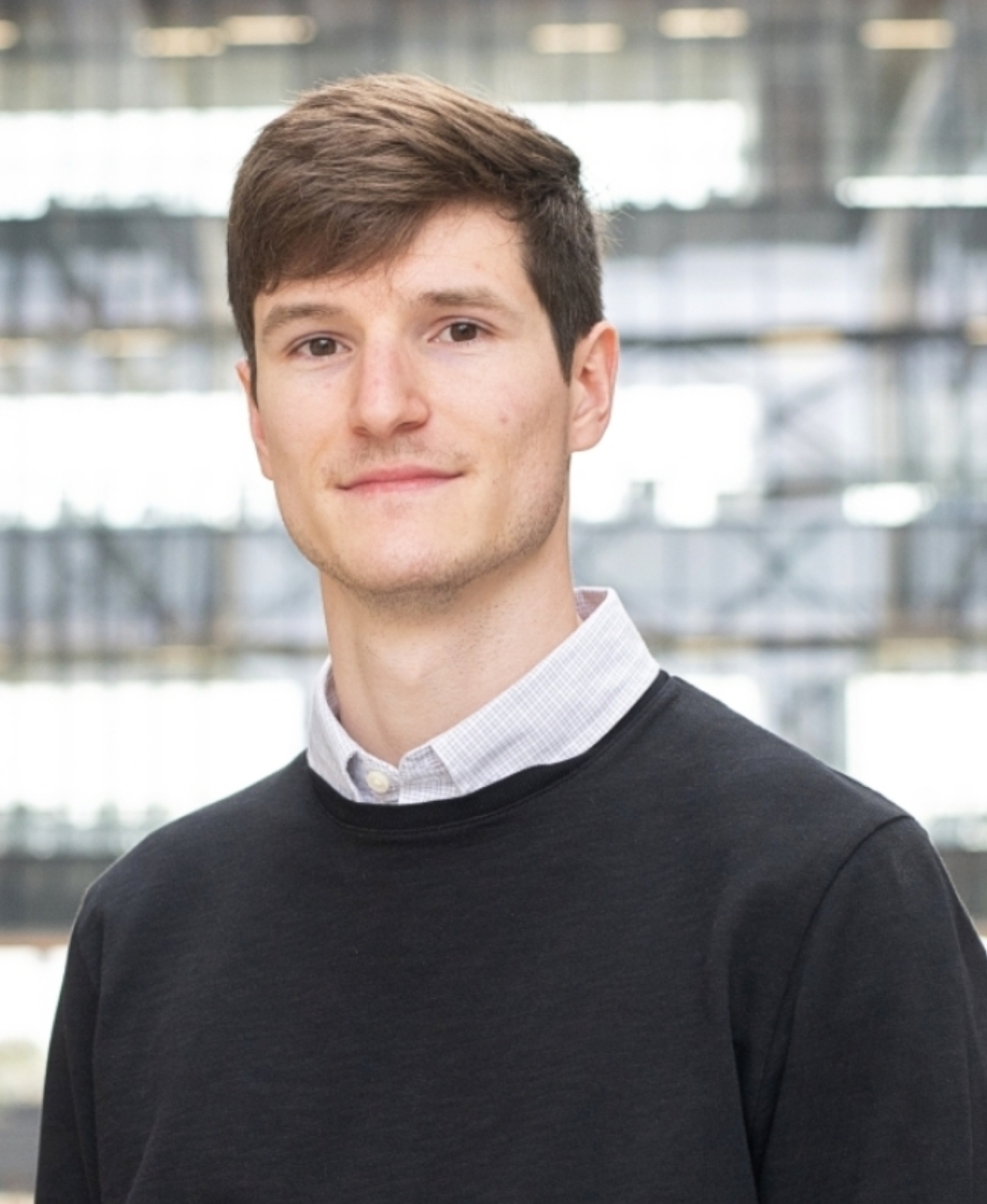}}]{Ian~P.~Roberts}
(M'23) received the B.S.\ degree in electrical engineering from the Missouri University of Science and Technology and the M.S.\ and Ph.D.\ degrees in electrical and computer engineering from the University of Texas at Austin, where he was a National Science Foundation Graduate Research Fellow with the Wireless Networking and Communications Group. 
He is currently an Assistant Professor in the Department of Electrical and Computer Engineering at the University of California, Los Angeles (UCLA).
His research interests are in the theory and implementation of millimeter-wave systems, in-band full-duplex, satellite communication, and other next-generation technologies for wireless communication and sensing.
He has industry experience developing and prototyping wireless technologies at AT\&T Labs, Amazon, Sandia National Labs, a startup, and a defense contractor. 
In 2023, he received the Andrea Goldsmith Young Scholars Award from the Communication Theory Technical Committee of the IEEE Communications Society.
\end{IEEEbiography}%

\begin{IEEEbiography}[{\includegraphics[width=1in,height=1.25in,clip,keepaspectratio]{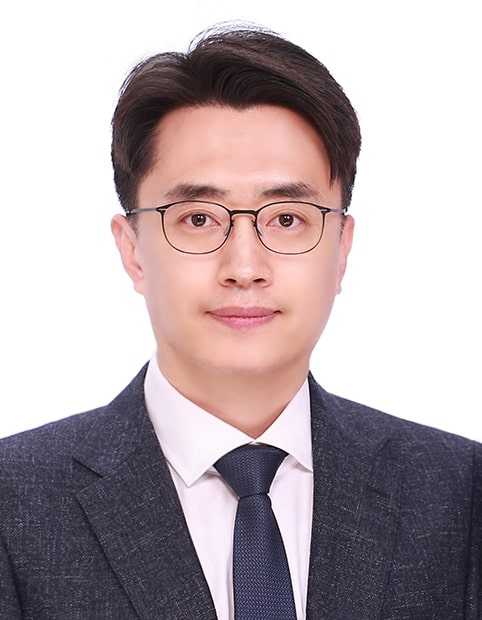}}]{Chan-Byoung Chae} (Fellow, IEEE) received the Ph.D. degree in electrical and computer engineering from The University of Texas at Austin (UT), USA in 2008. Prior to joining UT, he was a Research Engineer at the Telecommunications R\&D Center, Samsung Electronics, Suwon, South Korea, from 2001 to 2005. He is currently an Underwood Distinguished Professor and Lee Youn Jae Fellow (Endowed Chair Professor) with the School of Integrated Technology, Yonsei University, South Korea. Before joining Yonsei, he was with Bell Labs, Alcatel-Lucent, Murray Hill, NJ, USA, from 2009 to 2011, as a Member of Technical Staff, and Harvard University, Cambridge, MA, USA, from 2008 to 2009, as a Post-Doc. Fellow and Lecturer. 

Dr. Chae was a recipient/co-recipient of the IEEE ComSoc Heinrich Hertz Award in 2026, the IEEE ComSoc Education Award in 2026, the Korean Ministry of ICT and Science Award in 2024, the Korean Ministry of Education Award in 2024, the KICS Haedong Scholar Award in 2023, the CES Innovation Award in 2023, the IEEE ICC Best Demo Award in 2022, the IEEE WCNC Best Demo Award in 2020, the Best Young Engineer Award from the National Academy of Engineering of Korea (NAEK) in 2019, the IEEE DySPAN Best Demo Award in 2018, the IEEE/KICS Journal of Communications and Networks Best Paper Award in 2018 and 2026, the IEEE INFOCOM Best Demo Award in 2015, the IEIE/IEEE Joint Award for Young IT Engineer of the Year in 2014, the KICS Haedong Young Scholar Award in 2013, the IEEE Signal Processing Magazine Best Paper Award in 2013, the IEEE ComSoc AP Outstanding Young Researcher Award in 2012, and the IEEE VTS Dan. E. Noble Fellowship Award in 2008. 

Dr. Chae has held several editorial positions, including Editor-in-Chief of the IEEE Transactions on Molecular, Biological, and Multi-Scale Communications, Senior Editor of the IEEE Wireless Communications Letters, and Editor of the IEEE Communications Magazine, IEEE Transactions on Wireless Communications, and IEEE Wireless Communications Letters. He was an IEEE ComSoc Distinguished Lecturer from 2020 to 2023 and is an IEEE VTS Distinguished Lecturer from 2024 to 2025. He is an elected member of the National Academy of Engineering of Korea.
\end{IEEEbiography}

\vfill

\end{document}